# Automated Image Usage to Enhance Issue Reports

**Xuchen Tan**[1] | **Deenu Gengiti**[1] | **Maleknaz Nayebi**[1]

[1]EXINES Lab, York University

**Correspondence**
Lassonde School of Engineering, York University, Toronto, ON, M3J 1P3, Canada
Email: swithin@yorku.ca

**Funding information**

**Background**: Text-only bug reports are often inefficient. While images can improve clarity, developers lack guidance on when and what to share, hindering communication and slowing down bug resolution. **Objective**: To determine which bug reports benefit from images, recommend appropriate image types, and evaluate an automated tool, ImageR, that provides these suggestions. **Methods**: We trained machine learning models, including a fine-tuned BERT, on a dataset of over 34,540 Bugzilla reports. The resulting tool, ImageR, was evaluated using quantitative performance metrics and a qualitative survey with 12 developers. **Results**: ImageR predicted the need for an image with an F1-score of 0.77. In our study, 75% of developers found the tool’s recommendations to be practically useful. **Conclusion**: This work introduces and validates the first automated tool for recommending images in bug reports, demonstrating a promising path for visual productivity tools in software engineering.

**Abbreviations:**

# 1 | INTRODUCTION

Identifying, reporting, and resolving issues is crucial for maintaining high-quality software products. Traditional text-based reports often fail to capture the full details or complexities of a problem, leading to misunderstandings, incorrect diagnoses, and longer resolution time [1]. To improve it, several tools have been developed [2, 3]. Current recommendation systems and productivity tools for software development primarily rely on textual information. A substantial body of research has focused on bug triaging, resolution management, and developer recommendations [4], which is based on numerical data, such as bug metadata, or textual descriptions and/or the reproduction steps [5, 6].

Developers are increasingly using images in communications on social coding platforms [7], providing complementary context for comprehending the text of bug reports [8]. A study by Bettenburg et al. [1] involving developers from large open-source projects, including Mozilla, highlighted the benefits of using screenshots in issue reporting but also pointed out a significant lack of tool support for this practice. Subsequent studies in 2020 and 2021 by Nayebi and Adams [7, 8] showed a 200% increment in the number of images submitted by developers on Mozilla and Stack Overflow between 2013 and 2018. Research shows that images can significantly improve the clarity and usefulness of issue reports by providing essential additional information [8]. Recent studies on the use of images on Stack Overflow and Mozilla [7, 8, 9] indicate that images can significantly reduce the turnaround time for bug resolution and Q/A tasks and improve understanding of the subject matter.

Our preliminary research showed that 89.9% of developers encounter issues where a visual representation would have expedited the understanding and resolution process. For instance, UI-related problems and graphical discrepancies are often complex to describe accurately in words alone. In a survey conducted among 168 software development professionals, 86.9% reported that screenshots or diagrams helped them understand an issue that was unlikely to be solved using text-only descriptions. Furthermore, bug resolution time was reduced by an average of 30% when images were included in the reports or the questions [8].

Bugzilla, Mozilla’s open-source bug repository, which has been the subject of several research studies [10], has shown an increasing number of issues that include images. Starting in 2013, Bugzilla saw an average increase of 5.6% in the number of issues with attached images per year [7]. In fact, for 67% of the issue reports in Bugzilla, images are only added after the initial response to a bug report and at the request of the community to understand the issue better. There are no structured guidelines on whether, when, and what types of images could be included to facilitate bug triaging. This lack of guidance often results in missed opportunities and longer turnaround time [8].

We argue that different types of images can be added to certain issue reports in Bugzilla to enhance clarity and facilitate the bug triaging and prioritization process. This study focuses on identifying which issues would benefit from images and what types of images are most useful. Our goal is to equip developers with the knowledge and tools to make their issue reports more comprehensive, facilitating quicker and more accurate resolutions. Ultimately, this will lead to better software quality and increased team productivity. Specifically, we address the following research questions (RQs):

**RQ1:** Which issue reports benefit most from including images?
Not every issue has and can benefit from adding images, and identifying the issues that can benefit from attaching a screenshot is not trivial. We approach the question using supervised learning. Based on the historical issue reports we retrieved from Bugzilla between 1994-09-01 and 2022-07-19, we benchmarked with various classification techniques using issues’ metadata (e.g., bug priority, component, severity, etc.) and the issues’ textual content using sequence-to-sequence models for this prediction.

**RQ2:** What types of images should a developer add for an issue report?

For each issue identified that would benefit from attaching images, we recommend specific types of images that developers should add to the issue report. For this task, we relied on the ten categories of images defined in previous research [7] and offered a set of image types. We use supervised learning to answer this question. We experimented with classifiers using issues metadata and sequence-to-sequence models using the text content of the issue reports.

As a result of comprehensive benchmarking, we developed a recommendation engine and a plugin tool called *ImageR*. *ImageR* first determines whether an issue requires an image based on the findings from **RQ1**. If an image is needed, the types of images are suggested to developers for improved communication based on the results from **RQ2**. *ImageR* incorporates classic machine learning models, deep learning models, and ensemble learning techniques. We then qualitatively evaluated the methods and the tool by addressing **RQ3**:

**RQ3:** How do developers perceive the value of recommendations by *ImageR*?

We performed a qualitative analysis with software developers using our tool extension to report issues in Bugzilla. We surveyed 12 software developers reporting 90 bug reports on the usefulness of *ImageR* and their perceived accuracy of its predictions. The survey utilized a convenience sampling strategy, and the participants included our colleagues, undergraduate, and graduate students, and software developers we are connected with on **LinkedIn**. We further aggregated their feedback for future improvements.

The main contributions of this work include:

1. Developing the first model that incorporates classic machine learning models, deep learning models, and ensemble learning techniques to improve the bug report process and enhance developers’ productivity using visual aids.

2. Creating a recommendation engine and plugin tool, *ImageR*, enhances bug report communication through complementary images.

3. Conducting a quantitative benchmarking of different techniques and a qualitative survey study with 12 software practitioners to demonstrate the utility of *ImageR*.

4. Compiling a dataset of historical issue reports with image attachments from *Bugzilla*.

Our work provides unique contributions by addressing a gap in existing research on the role of images in issue reporting. Unlike prior studies, which primarily focus on textual or metadata-driven analysis, ImageR is the first to integrate image necessity prediction (RQ1) and image type recommendation (RQ2) into the issue reporting process. Previous recommendation systems for bug triaging have largely emphasized text-based data, overlooking the potential of visuals to enhance clarity and communication in issue reports. By introducing a tool that leverages the visual dimension, our approach offers a novel perspective on improving the quality and efficiency of issue reporting. Furthermore, ImageR is grounded in robust empirical evaluation, utilizing Bugzilla’s historical data and real-world examples to validate its effectiveness.

In what follows, we discuss the design of the case study and the data used for our analysis in Section3. We then introduce the methodology and the steps taken by detailing relevant machine learning details in Section 4. We present our results in Section 5 and discuss different design options and their impact in Section 6. We then discuss the threats to the validity of our study in Section 7 followed by the related work in Section 8. We also made our dataset and evaluation results publicly available in the online supplemental material.

# 2 | THE PROMISE OF IMAGER: AN ILLUSTRATIVE EXAMPLE

To help readers better understand the problem and the intended outcome of our approach, we present an illustrative example in this section. This example, inspired by similar methodologies in prior research [7, 11, 12], provides a concrete scenario to demonstrate the potential of our solution. While this single example represents a "happy scenario" where the tool succeeds in supporting developers, it is intended to illustrate the vision and functionality of our method, not to generalize across all cases. Further results and experimentation are provided later to address broader applicability and limitations.

A software development team works on Firefox, a widely used, multi-platform web browser. John Doe, one of the developers, encounters a frustrating issue while testing the user interface (UI) on a new version of the Firefox browser. The problem involves a wrong SVG favicon being displayed in the dark mode of Firefox, which could confuse users and lead to a poor experience. John decides to file a bug report in Bugzilla. He opens his Chrome browser, navigates to the Bugzilla bug filing page, and selects “Firefox” as the product (as shown in Figure 1a - step a). Next, he fills in the details: categorizing the issue as a “Defect”, selecting “Theme” as the component, and specifying “Firefox 101” as the version. In the Summary field, John types “svg favicon no longer respects @media (prefers-color-scheme: dark)” and provides a detailed description of the problem (as shown in Figure 1b - step b). John follows by explaining the problem and pressing the submit button on Bugzilla. ImageR, as a Chrome extension, analyzes the content and metadata of the bug report before final submission and provides John with a recommendation (as shown in Figure 1c). The tool’s feedback is delivered in two parts:

1. **Image Necessity:** ImageR determines that an image attachment would significantly enhance this bug report’s clarity, given the UI issue’s visual nature.

2. **Image Type Recommendation:** ImageR suggests that John should attach a screenshot highlighting the UI misalignment, particularly showing the “Code” and “Desired Output”. This recommendation is based on ImageR’s understanding of similar past reports where visual evidence was crucial for quick diagnosis and resolution.

Following ImageR’s recommendation, John screenshot the misaligned buttons on the Firefox Accounts page. He attaches this image to the bug report and submits it through Bugzilla.

When Tina, another developer on the team, reviews the bug report, she immediately understands the issue, thanks to the attached screenshot. The visual evidence eliminates the need for further clarification, allowing Tina to quickly identify the underlying problem and implement a fix. As a result, the bug is resolved efficiently, reducing the time from report to resolution and ensuring a smoother user experience in the next Firefox release.

This is an issue example in reality, issue ID: 1772632 [1], which is submitted without any image by a Bugzilla user. Yet, after four posts and two days within the issues thread and the discussion, another developer, like Tina, asked for screenshots to help reproduce the issue. After submitting the screenshot, the issue was understood, resolved, and closed. However, it took six days from the opening to the closing of the issue, whereas with ImageR, the immediate and automated process helps add images by predicting and prompting recommendations about their usefulness. Hence, we foresee a faster turnaround time for this issue.

The impact of the ImageR extension tool is also apparent, as evidenced by a comparison between issue reports with and without image attachments conforming to ImageR’s recommended image types (Figure 2). Figure 2a presents the issue report of the same issue ID: 1772632, containing only plain text, without any image attachment, as it was submitted in reality. In contrast, Figure 2b shows the enhanced version of this issue report with an image attachment we envision can be achieved using ImageR that adheres to the image types recommended.

[1] https://bugzilla.mozilla.org/show_bug.cgi?id=1772632

# 3 | EMPIRICAL DESIGN

We answered our research using Bugzilla open-source data and followed multiple studies designed to enhance the productivity of software developers in a team.

## 3.1 | Gathering and Pre-processing Bugzilla Issues

In the Bugzilla issue tracking system, developers can open issues, typically addressed or followed up by at least one other developer. The issue, along with the follow-up posts, forms an issue thread. We collected data on issues with image attachments from Bugzilla between 1994 and 2022, focusing on the twelve main products of the Mozilla orga-nization. The issues within Bugzilla encompass various attributes, and we gathered and experimented with (*product*, *severity*, *priority*, *status*, *component*, *operating system*, *platform*, and *keywords* in our modeling and feature selection process in **RQ1** and **RQ2**. Furthermore, previous studies have shown that issues with images tend to have shorter lengths and are more likely to receive responses in a shorter period [8]. Hence, we also gathered data on the *number of replies* in the issue thread and the *length of the issue descriptions* as part of the issue’s metadata to address our research question. Table 1 lists all the metadata and their description.

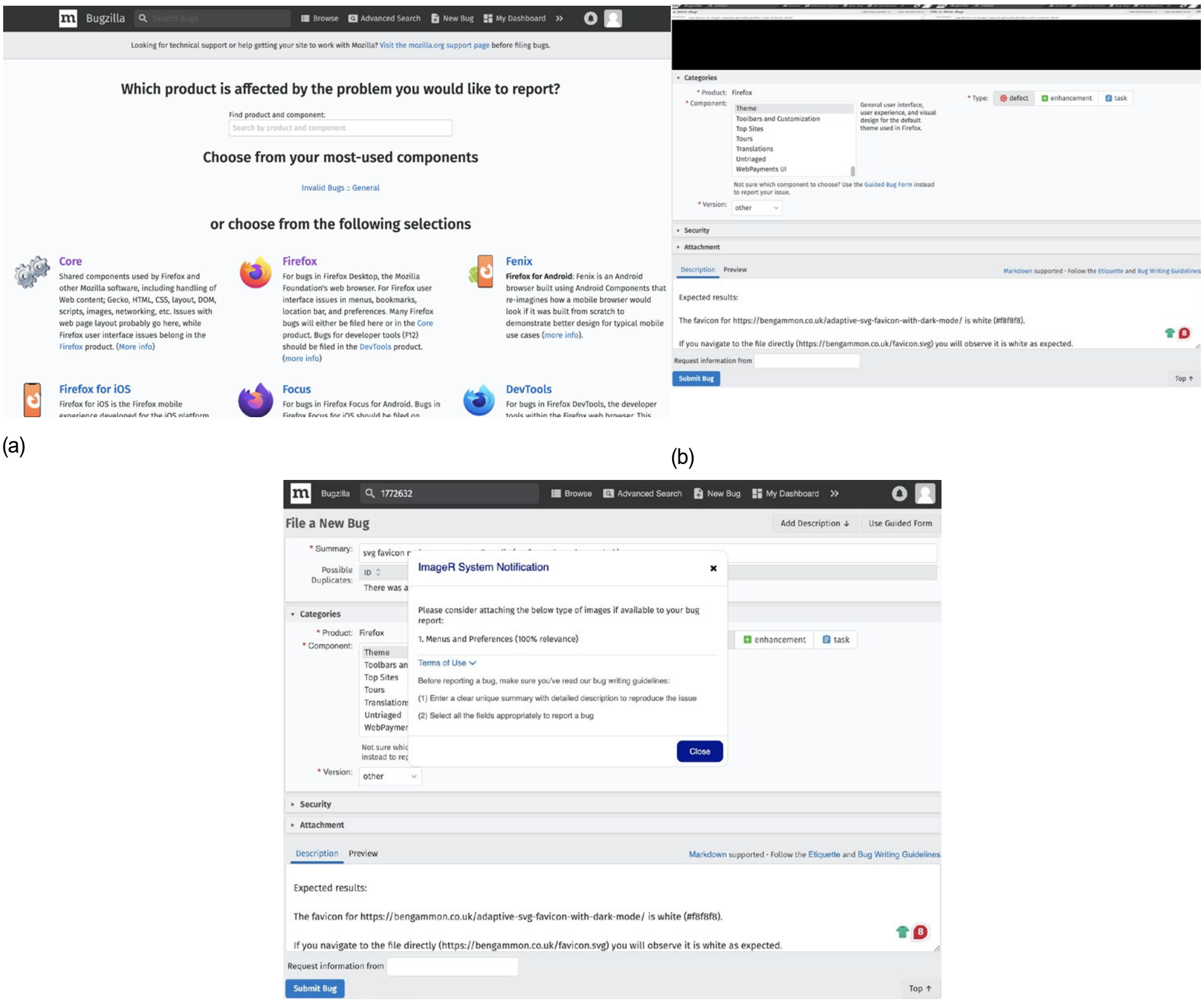

(c)

**FIGURE 1** An example of step-by-step operation of our tool ImageR by progressive screenshots in three steps: (a) Bugzilla product selection, (b) inputting the bug attributes, and (c) ImageR recommends whether the developer should attach an image to this bug report given the input information and if so the type of the image .

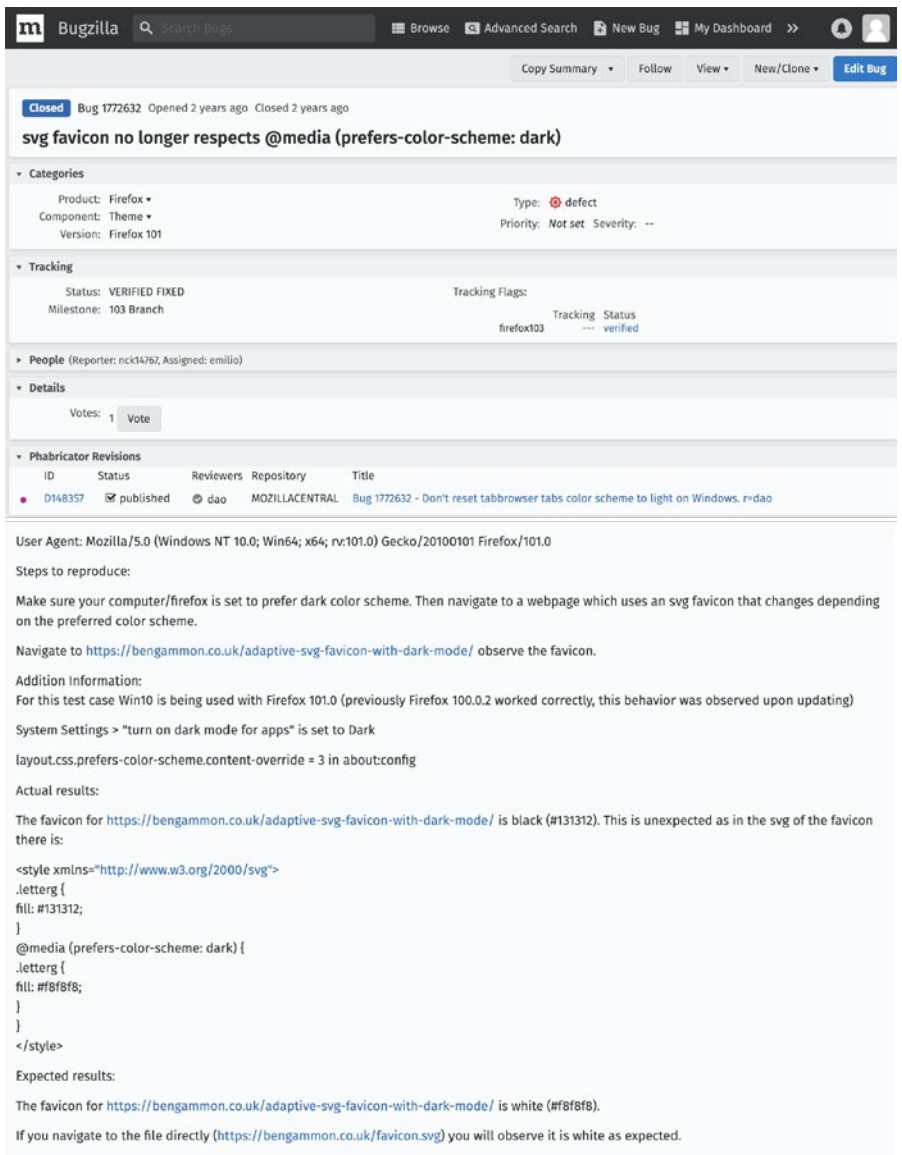

(a)

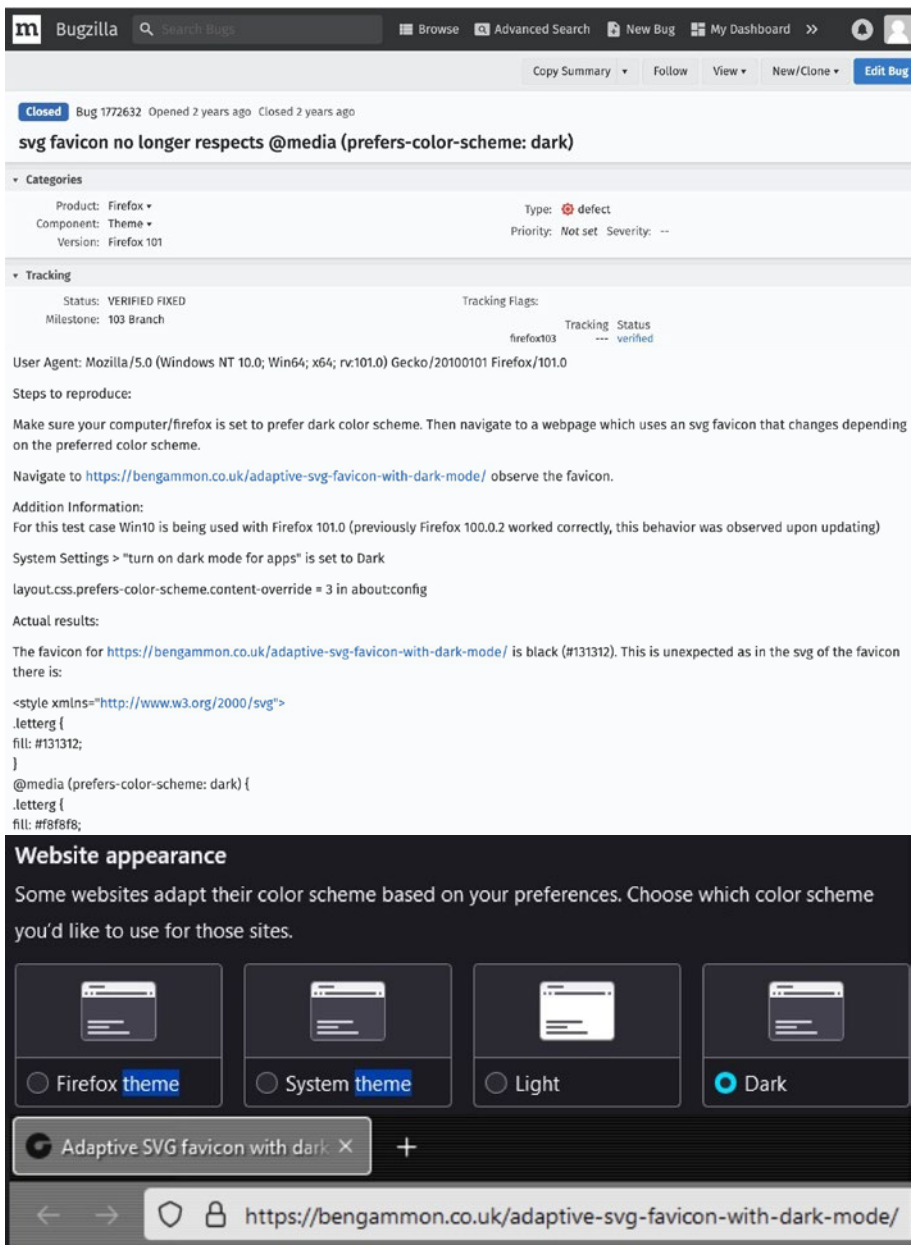

(b)

**FIGURE 2** An effect comparison between two issue report versions of the issue ID: 1772632: (a) without ImageR’s recommended attachment and (b) with ImageR’s recommended attachment.

Moreover, we used the *issue summaries* as a condensed information form for our prediction tasks. These summaries are mandatory fields provided by developers when submitting an issue. They are manually created abstracts of the issues and are composed in natural language text. Consequently, we conducted standard text pre-processing steps to prepare for our machine-learning tasks. These steps encompassed lowercasing all words, removing stop words using the default list from NLTK, and eliminating punctuation, noise, insignificant symbols, and emojis. Subsequently, we performed text lemmatization to map words to their root forms. We used these pre-processed summaries to address **RQ1** and **RQ2**.

For our analysis in **RQ1** and **RQ2**, we gathered 34,540 issue reports with image attachments from *Bugzilla*. This data was collected using the Bugzilla REST API. Due to the limitations of the API, we first focused on collecting issues with attachments. However, not all these attachments are images. Hence, after gathering issues with attachments, we determined the type of attachment file. Whenever the attachment was in the format of avif, jpeg, png, gif, bmp, tiff, svg+xml, or webp, we classified it as an image.

Consequently, we identified 17,270 issues with at least one image posted in the initial bug report. These issues were distributed across twelve main Mozilla products, spanning from September $1^{st}$, 1994, to July $19^{th}$, 2022. In this study, we considered only the screenshots uploaded by the original reporter, discarding any images later added by other developers in the thread. To create a class-balanced reference dataset, we randomly selected the same number of image-free issues (17,270) from Bugzilla, drawn from the same 28-year window.

**TABLE 1** The list of retrieved metadata information from Bugzilla. The fields defined by the developers at the time of issue submission are labeled as *developer defined*, while those defined later in the thread and by the community engagement are categorized as *Bugzilla defined*.

| Field | Description | Source |
| --- | --- | --- |
| Type | The type of issue, defect, task, or enhancement. | Bugzilla defined |
| Summary | A few words length of the problem description. | Developer defined |
| Description | A detailed description of the issue. | Developer defined |
| Product | The software product affected by the issue. | Bugzilla defined |
| Severity | A rating indicating the impact of the issue. | Bugzilla defined |
| Priority | A rating indicating the importance of fixing the issue. | Bugzilla defined |
| Status | A status indicating the current state of the issues. | Bugzilla defined |
| Component | The component of the software that is affected by the issue. | Developer defined |
| Operating System | The operating system on which the issue was observed. | Developer defined |
| Platform | The hardware platform on which the issue was observed. | Bugzilla defined |
| Number of replies | The number of responses to a submitted issue report (thread length) | Researcher calculated |
| Description length | The number of characters of the issue description. | Researcher calculated |

## 3.2 | Labeling Nature of Images attached to each Issue

To answer **RQ2**, we must label the training dataset as the nature of images. We used the 10 labels introduced by Nayebi et al. [7] for categorizing the images. These labels are *Code*, *Run Time Error*, *Menus and Preference*, *Program Input*, *Desired Output*, *Program Output*, *Dialog Box*, *Steps and Processes*, *CPU/GPU performance*, *Algorithm/Concept Description*.

For this labeling task, similar to many image processing studies [13, 14], we used Amazon Mechanical Turk (MTurk) [2]. MTurk is often used for data annotation in different contexts, including advanced image processing and captioning data sets such as the highly cited and used ImageNet dataset [15]. Following this literature, we structured the task so three workers labeled each image. In addition, we specifically invited “professional workers” with a proven background in “IT services and industry” who had an acceptance rate exceeding 75% on the MTurk platform.

We went a step further by manually controlling the quality of these labels. Afterward, one of the authors checked the labels received manually and marked any unjustified labels. We then discussed these with the team and adjusted the labels for any disagreements. As a result, we labeled 30% of the images we gathered from Bugzilla. 492 distinct workers labeled 6,234 images so that three workers labeled each image, and we adjusted 11.1% (695) of the image labels by discussing and voting within the research team.

[2] https://www.mturk.com

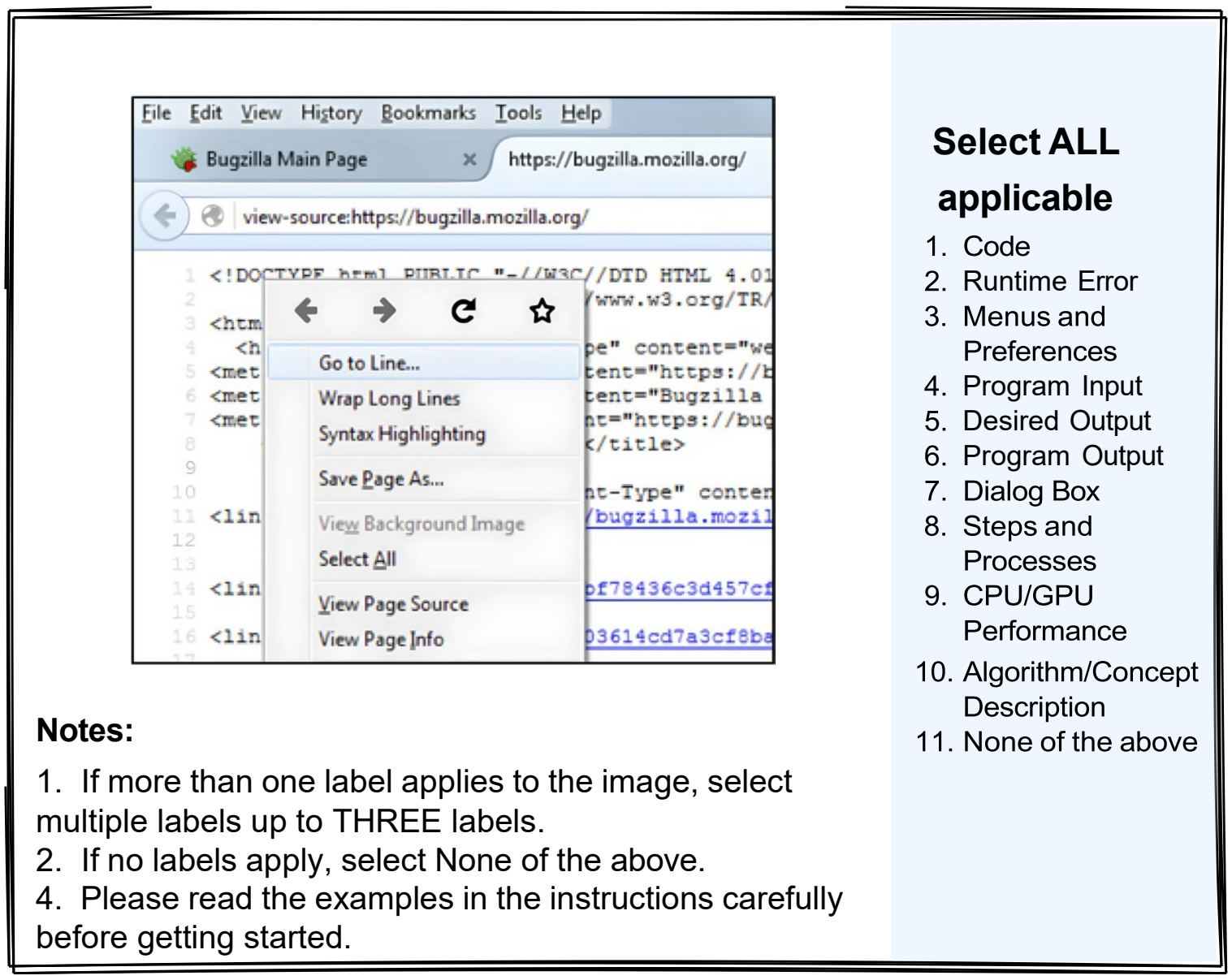

**FIGURE 3** An example of an Amazon Mturk task presented to workers for labeling image types. The right-side menu displays a list of 10 labels from which each worker can choose up to three for the displayed image.

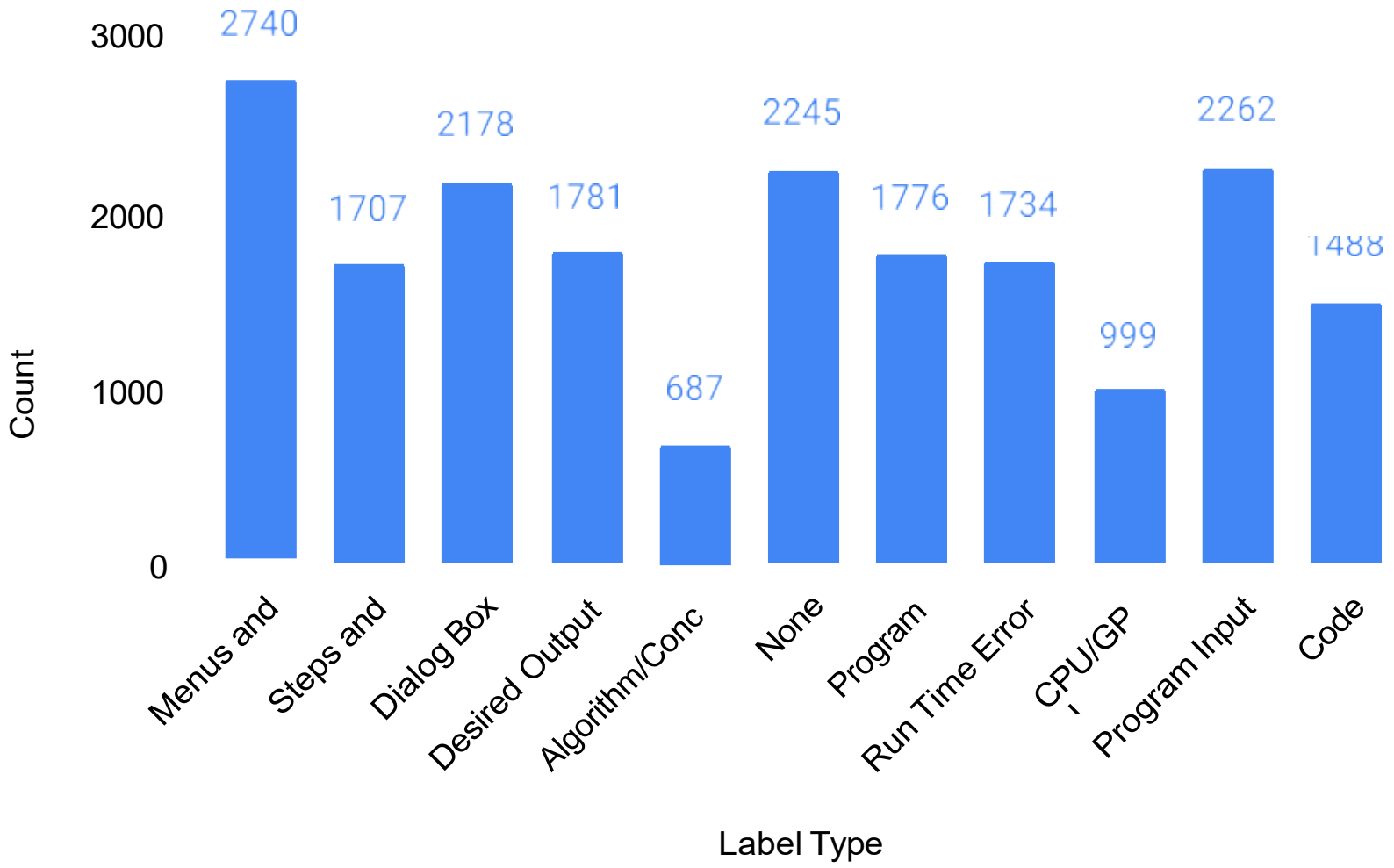

**FIGURE 4** The histogram showing the number of correctly labeled images in **RQ2**.

Each image in the dataset is annotated with a set of labels, where each image $Img_i \in Images$ can be assigned up to three labels from a fixed set of 10 categories: $Labels = lbl_0, lbl_1, \ldots, lbl_9$. These labels capture distinct visual elements present in the screenshots (e.g., code, error message, IDE). Labeling was performed by Amazon Mechanical Turk (MTurk) workers, denoted as $w$.

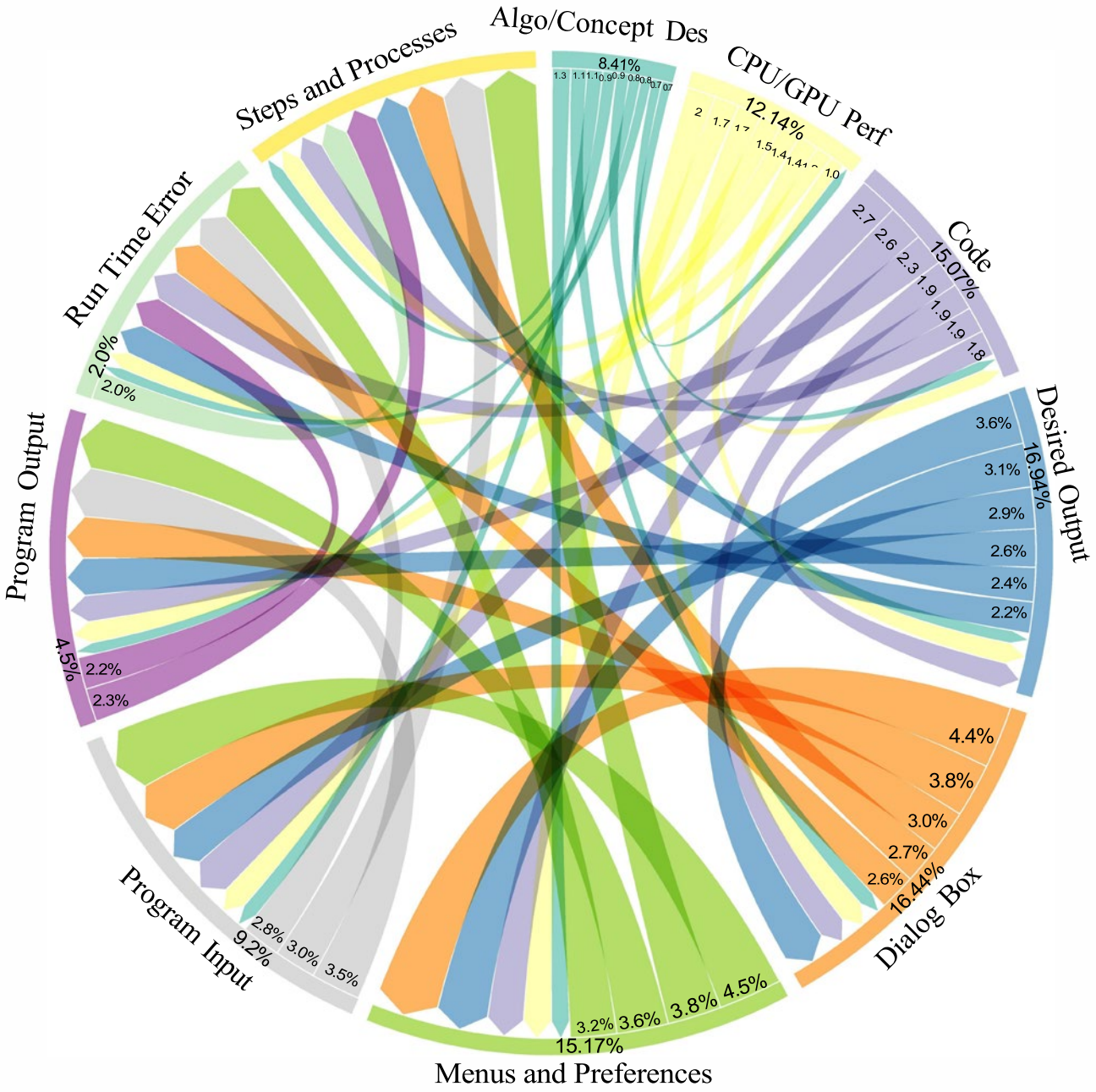

**FIGURE 5** The chord diagram to show the relationship between 10 candidate labels in the dataset of RQ2.

$$0 \leq \sum_{w=1}^{3} Votes_w(Img_i, lbl_j) \leq 3 \tag{1}$$

Here, $Votes_w(Img_i, lbl_j)$ represents whether worker $w$ assigned label $lbl_j$ to image $Img_i$ (with 1 for a vote and 0 otherwise). The sum ranges from 0 to 3, indicating how many of the three workers selected that label for a given image.

We represent each image with its labels in our Machine Learning models for **RQ2** as a vector of 10 items, where each item can have a value greater than or equal to zero and less than four (each image can be categorized and labeled with as zero, one, two, or three category types). Figure 3 demonstrates an example task for a worker on Mturk, while Figure 4 provides an overview of the distribution of the 10 labels that were assigned by workers to our set of 6,234 images.

Figure 5 shows a chord diagram that visualizes the relationships between labels in our dataset, based on how often they co-occurred in the crowd annotations. The ribbons between labels represent these connections, with wider ribbons indicating a higher percentage of images where the two labels appeared together. This visualization helps illustrate the underlying structure of the dataset and the dependencies between different aspects captured in the screenshots.

For instance, the connection between Menus and Preferences and Program Input has the highest co-occurrence percentage (4.48%), followed closely by Menus and Preferences with Dialog Box (4.40%) and Steps and Processes (3.80%). These interactions represent workflows essential for configuration and user input processing.

Other notable connections include Dialog Box with Program Input (3.78%) and Menus and Preferences with Desired Output (3.65%) or Program Output (3.64%). While less frequent, interactions such as Algorithm/Concept Description with CPU/GPU Performance highlight more specialized workflows.

By identifying these patterns, the visualization aids in understanding the main mutualities between the labels used for training and testing ImageR.

# 4 | EMPIRICAL METHODOLOGY

We discuss the empirical methodology of our case study design on Mozilla in what follows.

## 4.1 | Predicting Whether an Issue Should Include an Image (RQ1)

In **RQ1**, we aim to predict whether a given issue should include an image attachment. This task involves binary classification, where the prediction outcome indicates whether adding images to an issue would improve developers’ communication based on historical data from Bugzilla. We used issue summaries and metadata for this classification, as detailed in Table 1. As this is the first study in this context, we conducted a benchmark using multiple techniques to assess the performance of various methods in determining whether an image should accompany an issue. An overview of the methodology and benchmark is illustrated in Figure 6. To answer **RQ1**, we implemented three models:

1. *Metadata-based Classification*: We hypothesized that severity, priority, component, status, platform, and prod-

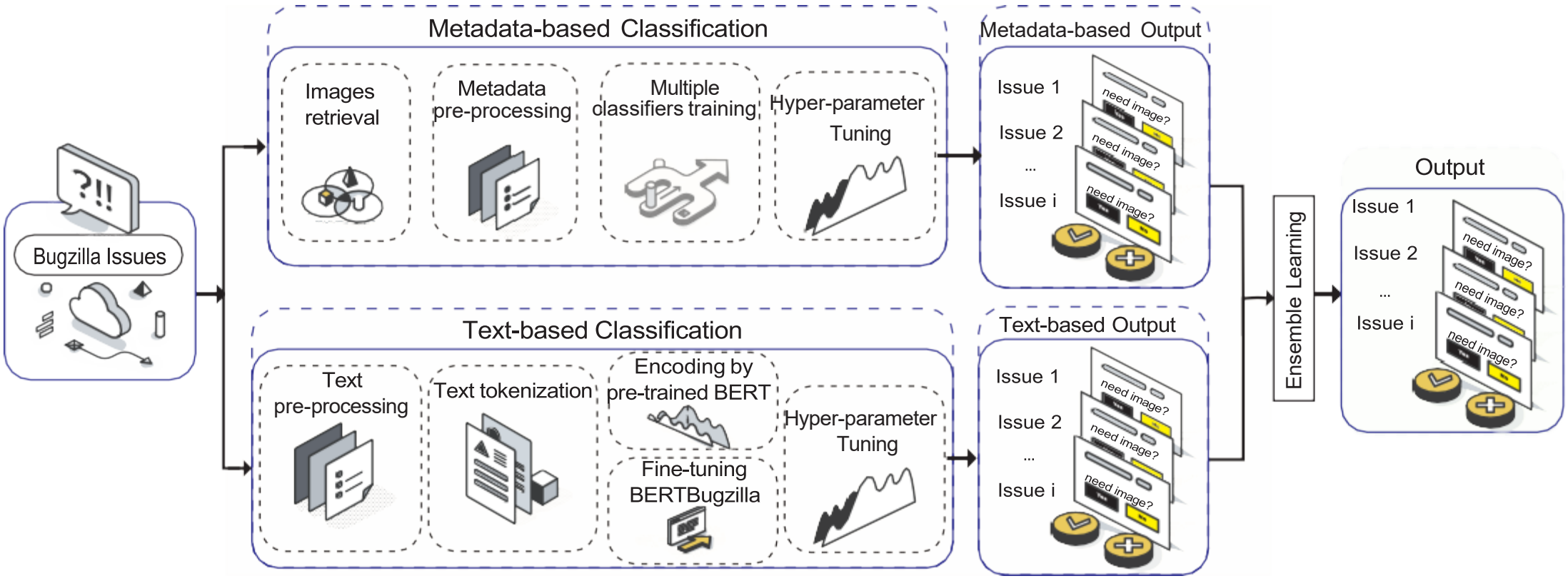

**FIGURE 6** The step taken to answer **RQ1** and determine whether an issue report should have images.

uct type might influence the need for an image attachment. Hence, benchmarking classifiers for driving analogy based on issues’ metadata.

2. *BugzillaBERT*: We hypothesized that the nature of the images described in the issue text could provide reasoning clues. Therefore, we trained classifiers using the text summaries of issue reports.

3. *Ensemble classification*: We used ensemble methods to get the most confident prediction and benefit from the best of the above models.

In the following, we discuss each of these models in sequence.

### 4.1.1 | Metadata-based Classification

We used the metadata information listed in Table 1 (overall 11 attributes except for issue summary) to train our models and predict whether an image attachment is needed for an issue report. The dataset comprised all the Bugzilla issues with image attachments, each with 11 features (metadata information except the issue summary) as presented in Table 1. First, we standardized the features using a standard scaler to scale them to unit variance. This pre-processing step ensured that all features contributed equally to the analysis. To optimize the attributes of Bugzilla issues, we performed feature selection using permutation on the *XGBoost classifier*. Permutation feature importance in *XGBoost* measures the significance of each feature in a predictive model by calculating the reduction in the model’s performance when the feature’s values are randomly shuffled. We also verified that the dataset is linearly separable by scree plot diagram analysis in Figure 10.

We also applied Principal Component Analysis (PCA) for possible dimensionality reduction. PCA is commonly used to reduce the dimensionality of datasets with redundant features into smaller features that capture most of the variance in the original data [16]. We used Python’s scikit-learn [3] for the PCA implementation. The explained variance criterion determines the number of principal components. As the scree plot diagram in Figure 10 shows, we found the optimal number of principal components is 11 using the Elbow method.

We benchmarked with four different classifiers, namely Random Forest (RF), XGBoost (XGB), Gaussian Naive Bayes (GNB), and Support Vector Machine (SVM) for this task. We performed hyperparameter tuning with *babysitting*, *random search*, and *grid search* methods during training to ensure optimal performance. The performance of the BERT model is highly dependent on hyperparameter tuning, and it is important to carefully select an appropriate hyperparameter tuning method to ensure optimal performance of the BERT model in specific tasks. Various techniques have been proposed for hyperparameter tuning, including the babysitting method, grid search, random search, Bayesian optimization, and population-based tuning [17, 18].

The main parameters in this study are Learning rate (LR), Maximum Sequence Length (MSL), Epoch, Batch size, and Dropout rate. We performed benchmarking with different setups to determine the best hyperparameter setup. The tuning results are shown in 5. Finally, we evaluated the performance of classifiers by cross-validation and reported our results in terms of F1-score and accuracy.

### 4.1.2 | *BugzillaBERT* model

We also implemented the BERT language model for text classification using the text summary of each issue report. BERT employs deep learning techniques to understand the contextual relationships between words. Initially pre-trained on a large corpus of text data using Masked Language Modeling (MLM), we used the pre-trained uncased BERT model, *BERT-base-uncased* [4], released by Huggingface [19], and fine-tuned it for our binary classification task. This model was initially trained using *Wikipedia* and *BookCorpus* data. We implemented *BugzillaBERT* by fine-tuning the pre-trained base model, *BERT-base-uncased*, with our dataset for our specific Bugzilla issues task. This dataset comprised 34,540 issue summaries, as discussed in 3, which were pre-processed to remove special characters, emojis, URLs, and punctuation. We then tokenized the text and prepared the input in the format required by the *BERT-base-uncased* model.

[3] https://scikit-learn.org/stable/

The model was trained using the AdamW optimizer to prevent overfitting and a learning rate scheduler. We employed babysitting and random search for hyperparameter tuning [20]. Babysitting involves closely monitoring the training process, including the loss and accuracy metrics, to make real-time adjustments to hyperparameters and training strategies. This method enables early detection of issues such as overfitting or underfitting. The key hyperparameters significantly influencing the model’s performance include Learning Rate (LR), Maximum Sequence Length (MSL), epochs, and batch size. Hyperparameter tuning aimed to identify the optimal combination of these parameters to maximize the F1-score while minimizing the average loss. Our training was based on the *BERT-base-uncased* model downloaded from the google-bert repository on Huggingface, and we used scikit-learn for evaluation metrics, including accuracy and F1-score.

The model was trained on Google Colab platform by a *NVIDIA Tesla P100-PCIe-16GB* GPU card.

### 4.1.3 | Ensemble learning models

To enhance the accuracy and confidence of our predictions, we employed an ensemble learning approach that combines the strengths of two models: the *Metadata-based Classifier* and *BugzillaBERT*. This combination is achieved using voting mechanisms [21]. Specifically, we implemented and experimented with three different voting strategies [22]:

- *Random voting:* If the classifiers disagree on whether an issue should include an image, the ensemble model randomly selects ’Yes’ or ’No’ by flipping a coin.
- *Negative voting:* In the case of disagreement, this strategy suggests that an image is unnecessary (selecting ’No’ to the **RQ1** question, indicating that no image is required for the issue).
- *Weighted voting:* When the classifiers disagree, this approach calculates the confidence for each classifier and votes for the one with higher confidence:

$$Confidence = \Delta | ((!P(\text{image}_{\text{needed}}), !P(\text{Image}_{(\text{not needed}}))| \tag{2}$$

We compare these strategies when reporting our results.

## 4.2 | What Should a Recommended Image Communicate? (RQ2)

As the result of **RQ1**, the developer gets a recommendation on whether adding an image to their text description would help them better communicate the issue report. **RQ2** focuses on providing further suggestions of what should be included in the image. Predicting whether an issue should consist of an image (RQ1) is essential, as it is the foundation for subsequent recommendations in RQ2. Recommending an image type without establishing the necessity of an image could lead to unnecessary or irrelevant suggestions, undermining the recommendation process. This task involved conducting a multi-label classification since an issue report could simultaneously be associated with multiple image types. For this task, we mainly focused on the (text) content of the issues for our prediction. We postulate that the issue’s metadata, including factors like priority and severity, might not be relevant when deciding the image’s type or content. Furthermore, we present the results of testing this hypothesis in Section 6.

[4] https://huggingface.co/bert-base-uncased

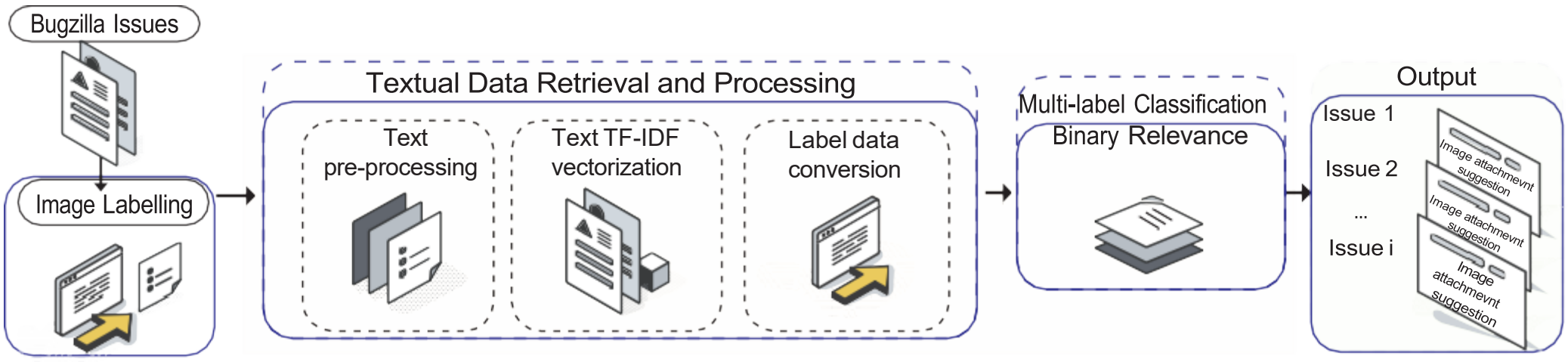

**FIGURE 7** The flowchart of **RQ2** to determine what type of image should be attached to an issue report.

We used the taxonomy provided by Nayebi and Adams [8] for identifying the type of image that can benefit the issues report. We used supervised learning using the data we labeled through crowdsourcing with MTurk workers (see Figure 4). Figure 7 demonstrates our methodology for **RQ2**.

We processed the text summaries through a standard pipeline, which included lemmatization using the NLTK library and removing special characters and punctuation. Subsequently, we applied TF-IDF vectorization to tokenize the text. The data transformation phase involved creating a multidimensional matrix that linked the text with a vector of labels, denoted as $labels =< lbl_0, lbl_2, ..., lbl_{10} >$, for each image. This matrix was then formatted to suit multi-label classification.

There are several strategies available to perform multi-label classification. One common approach is problem transformation, where the problem is treated as a set of single-label classification tasks [23]. Specifically, we used the problem transformation method, employing the binary relevance approach to address the multi-label classification task. This method involved training a binary classifier for each label using the Gaussian Naive Bayes algorithm. We implemented data augmentation techniques to mitigate class imbalance and the consequent overfitting problem to balance the training data for each label [24].

As a result of this process, the classifier generates eleven predictions for each issue. Each of these predictions indicates whether a particular image type is relevant or irrelevant to a given issue report. Each of these predictions can fall into one of four categories: True Positive (TP), True Negative (TN), False Positive (FP), or False Negative (FN) when compared to our manually labeled image dataset. To evaluate the model, we calculated the TP, TN, FP, and FN counts and reported the results.

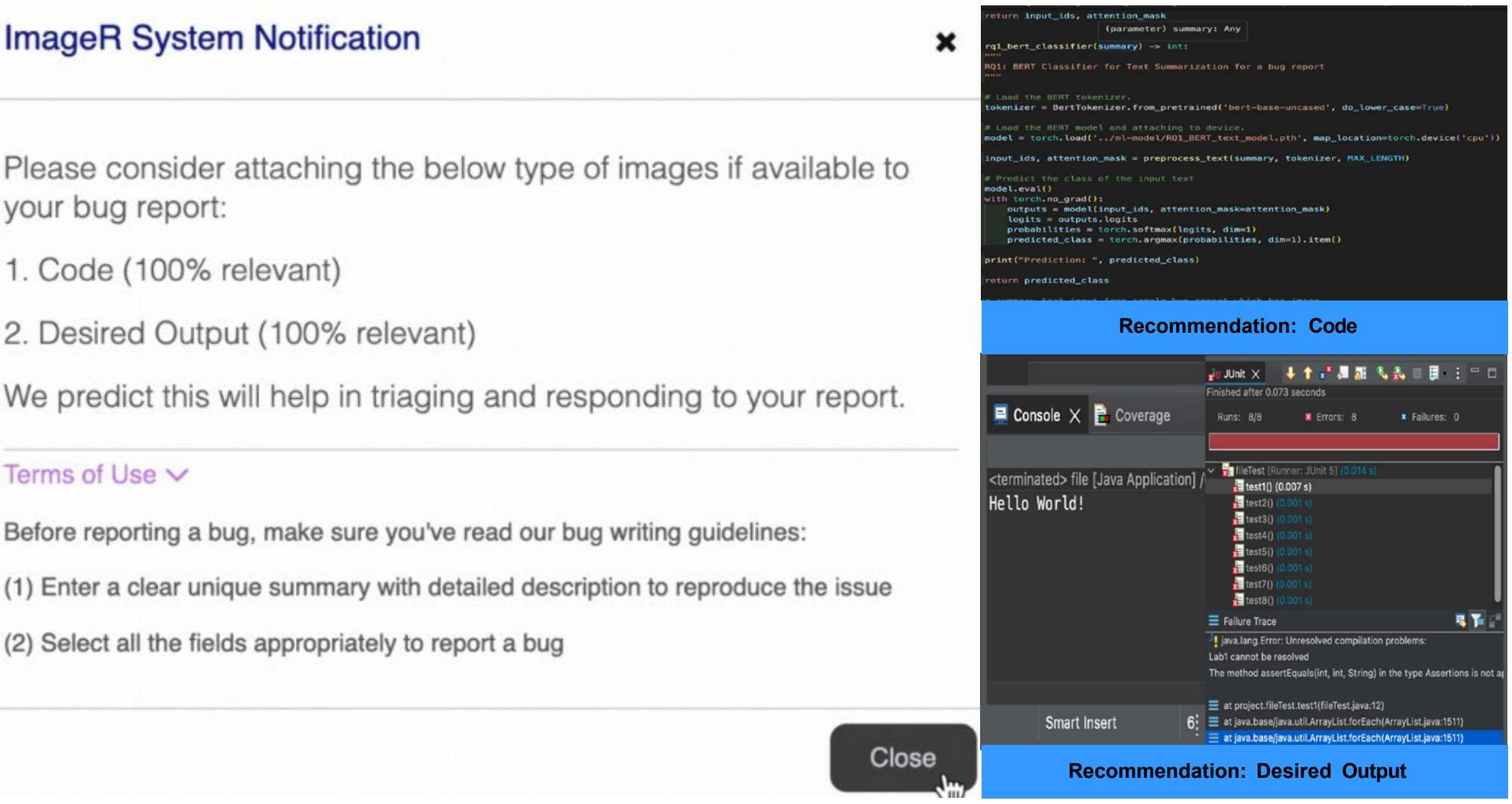

**FIGURE 8** A view of ImageR tool as provided to the developers in evaluating recommendation in **RQ3**.

## 4.3 | Qualitative Evaluation of Developers’ Perceived Value of Recommendations (RQ3)

We employed cross-validation using Bugzilla historical data to assess our methods in **RQ1** and **RQ2**. Additionally, we qualitatively investigated the usefulness and desirability of our method and recommendations by surveying software developers in **RQ3**. We asked software developers to what extent they found our recommendations for including images and their types helpful in their communication regarding software and code issues. We collected information on the participants and their demographics, asked them to use ImageR, and solicited their feedback about the design and the recommendations of our approach and tool. Table 2 shows these questions.

We reached out to our network to find volunteers for this qualitative evaluation, including developers who had worked on Mozilla projects and were connected with us through social media. Using convenience sampling [25], we recruited 12 developers who agreed to participate in our study.

We assigned each developer 15 issue reports along with our predictions for **RQ1** and **RQ2** and presented each issue report to a developer. After they finished reading the report, we showed them the image recommendations generated by our method. Subsequently, we asked the developer about the issue report:

Figure 8 illustrates an example of a recommendation result shown to the developers for this evaluation task. These recommendations are for an issue report with the following summary description: “Unable to log in to Bugzilla with auto-fill saved long credentials from Google Chrome browser.” Our model predicted that this issue would benefit from the inclusion of an image (RQ1) and that the image should contain screenshots of the *code* and the *Desired outcome*. In **RQ3**, participants are asked to evaluate the precision and usefulness of these two recommendations, specifically for the *Code* and *Desired Output*. On average, each developer spent 5.2 minutes evaluating each issue report and its recommendations.

To ensure the independence of the qualitative evaluation in RQ3 from the training data used in RQ1 and RQ2, we selected a distinct dataset derived from the test set of the final round of training. This test set comprised historical issue reports from Bugzilla that were not included in the training or validation data, ensuring that the data used in RQ3 was entirely separate from the data employed in the cross-validation process for RQ1 and RQ2.

| Questions | Scale |
| --- | --- |
| Q1. How many years of your experience in Software Engineering and Development | Years |
| Q2. How frequently do you share images in your daily life | 1 (never) - 5 (always) |
| Q3. How frequently do you share images related to software development | 1 (never) - 5 (always) |
| Q4. To what extent did you find the recommended images for the bug report accurate | 1 (no image is needed) - 5 (precise and useful) |
| Q5. Having all the recommendations, how do you evaluate the overall quality of the recommendations | 1 (less useful) - 5 (highly useful) |
| Q6. How useful were the recommendations on whether to attach an image or not | 1 (less useful) - 5 (highly useful) |
| Q7. Overall, how useful were the recommendations on the types of images to amend in your practice | 1 (less useful) - 5 (highly useful) |

**TABLE 2** Survey questions used for evaluating ImageR with software developers in **RQ3**.

Two developers independently evaluated each issue report. Consequently, with 12 participants evaluating 15 issues each, we conducted 90 issue evaluations for **RQ3**. We recruited participants using convenience sampling [26] by advertising the survey on our LinkedIn network.

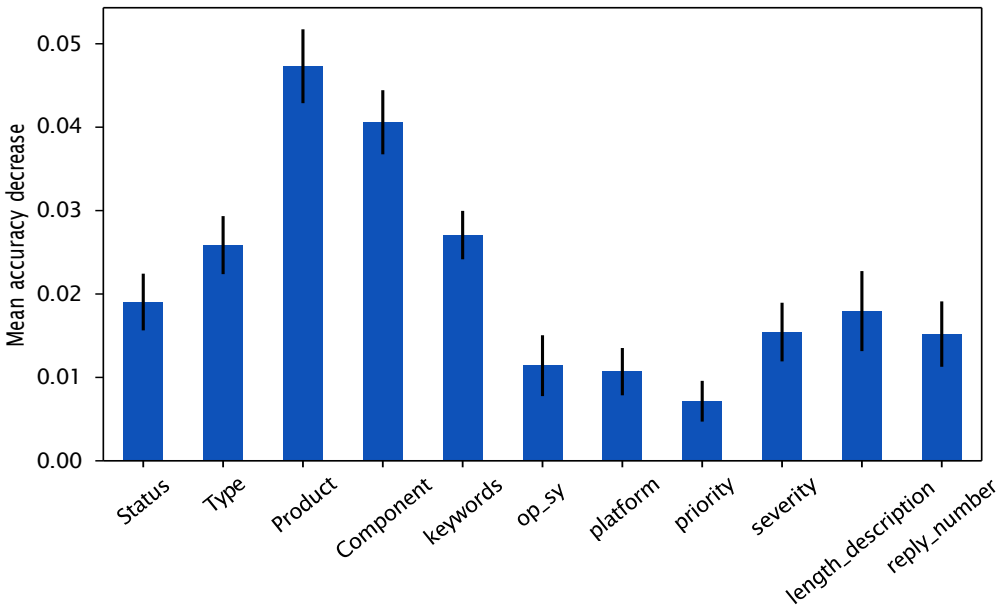

**FIGURE 9** **RQ1** Feature importance using permutation on XGBoost classifier.

s

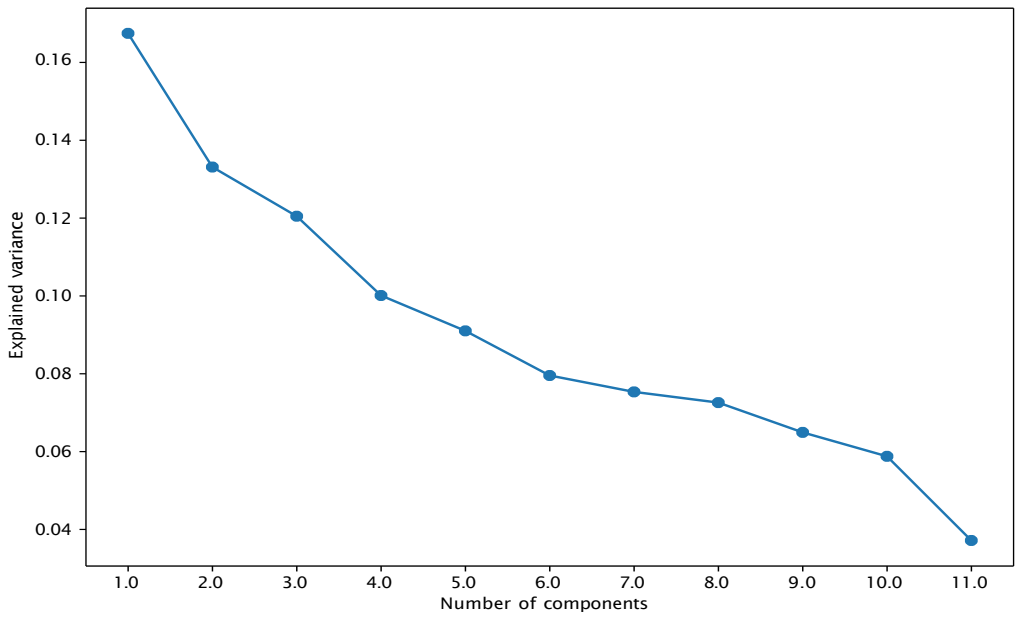

**FIGURE 10** A scree plot of metadata attributes for feature selection. The x-axis represents the component or factor number, ordered from the most important to the least important.

# 5 | EXPERIMENTATION RESULTS

In what follows, we discuss the results of research questions sequentially and following the empirical protocols discussed.

## 5.1 | Predicting Whether an Issue Should Include an Image (RQ1)

In this section, we present the evaluation results for all three classifiers (Section 4.1), predicting whether an issue report should include an image.

### 5.1.1 | Metadata-based classification

To address **RQ1** using metadata-based classification, we conducted feature selection to assess and optimize the attributes of Bugzilla issues used for training. For each Bugzilla issue report, we collected 11 metadata attributes (all attributes in Table 1 except the text summary). These attributes included *Status*, *Type*, *Product*, *Component*, *Keywords*, *Operating System*, *Platform*, *Priority*, *Severity*, *Length of Description*, and the *Number of Replies*. We explored the potential for dimensionality reduction using Principal Component Analysis (PCA).

When submitting an issue report, Bugzilla requires developers to provide various attributes, including *Component* and *Operating System*. These fields are standardized according to Mozilla’s community guidelines [27] and are uniformly applied to all issue reports in the historical dataset. Suppose Mozilla updates these attributes or introduces new ones in the future, and sufficient historical data becomes available. In that case, feature analysis on the updated data can be conducted to adjust the model. This ensures that the model remains accurate and relevant. Such adaptability allows ImageR to evolve alongside changing guidelines, maintaining its effectiveness over time.

Results of feature selection: We initially calculated pairwise correlations between these 11 metadata attributes. Among them, the *Operating System* and *Platform* exhibited the strongest correlation, with a coefficient of $0.56$. We systematically excluded one of these features at a time to assess the classification model. However, removing either the *Platform* or *Operating System* feature did not improve performance. All other correlations fell within the $[-0.2, 0.2]$ range, indicating a very weak relationship.

Furthermore, we used *mean accuracy decrease* to interpret the XGBoost classifier. Figure 9 displays the mean accuracy decrease for all features. This diagram illustrates the mean reduction in accuracy when each feature is randomly shuffled. It measures the resulting decline in the model’s performance [28]. Higher values of mean accuracy decrease indicate greater feature importance. According to Figure 9, *Product* and *Component* emerge as the most essential features. However, it’s worth noting that the differences in importance values, which fall into the range of [$0.00$ to $0.05$], are relatively small, consistent with the low correlations we observed earlier.

Since our initial results were inconclusive, we performed a Scree test further to interpret the outcomes of the PCA dimension reduction approach. Figure 10 displays the scree plot from our PCA analysis, illustrating the relationship between the number of components and the proportion of variance each component explains. This plot is instrumental in identifying the variance each component or factor accounts for. Typically, the scree plot is used to determine the optimal number of components by identifying an “elbow” which indicates the most significant components or features. However, as shown in Figure 10, our plot was anomalous, and no distinct elbow could be identified. Consequently, we did not achieve a meaningful reduction in dimensionality using PCA. Despite this, we conducted our analysis by training the metadata-based classifiers using all available components.

Prediction results using metadata: To determine the best-performing model for our task in **RQ1**, we conducted experiments using four baseline classifiers: Support Vector Classifier (SVC), Random Forest (RF), Gaussian Naive Bayes (GNB), and eXtreme Gradient Boosting (XGBoost), The dataset used comprised of 34,540 issues discussed in Section 3.1 and we applied several pre-processing steps as discussed in Section 3.1. We performed hyperparameter tuning with babysitting [29] (manually testing a few combinations) to find the optimal parameters of these machine-learning models. Based on our analysis, we selected the following hyperparameter configurations for training and evaluating our models: For Support Vector Classifier (SVC), we used the radial basis function (RBF) kernel, with the kernel coefficient set to ’scale’ and class weights adjusted to ’balanced.’ For Random Forest (RF), we chose 100 estimators with ’balanced’ class weights. For Gaussian Naive Bayes (GNB), we also applied ’balanced’ class weights. Finally, for XGBoost (XGB), we set ’scale_pos_weight’ to 1. All other hyperparameters were left at their default values.

**TABLE 3** The performance metadata-based classification in **RQ1**.

| Classifier | Precision | Recall | F1-score |
| --- | --- | --- | --- |
| SVC | 0.57 | 0.62 | 0.62 |
| Random Forest | 0.67 | 0.74 | *0.74* |
| Gaussian Naive Bayes | 0.56 | 0.61 | 0.58 |
| XGB | 0.67 | 0.74 | *0.74* |

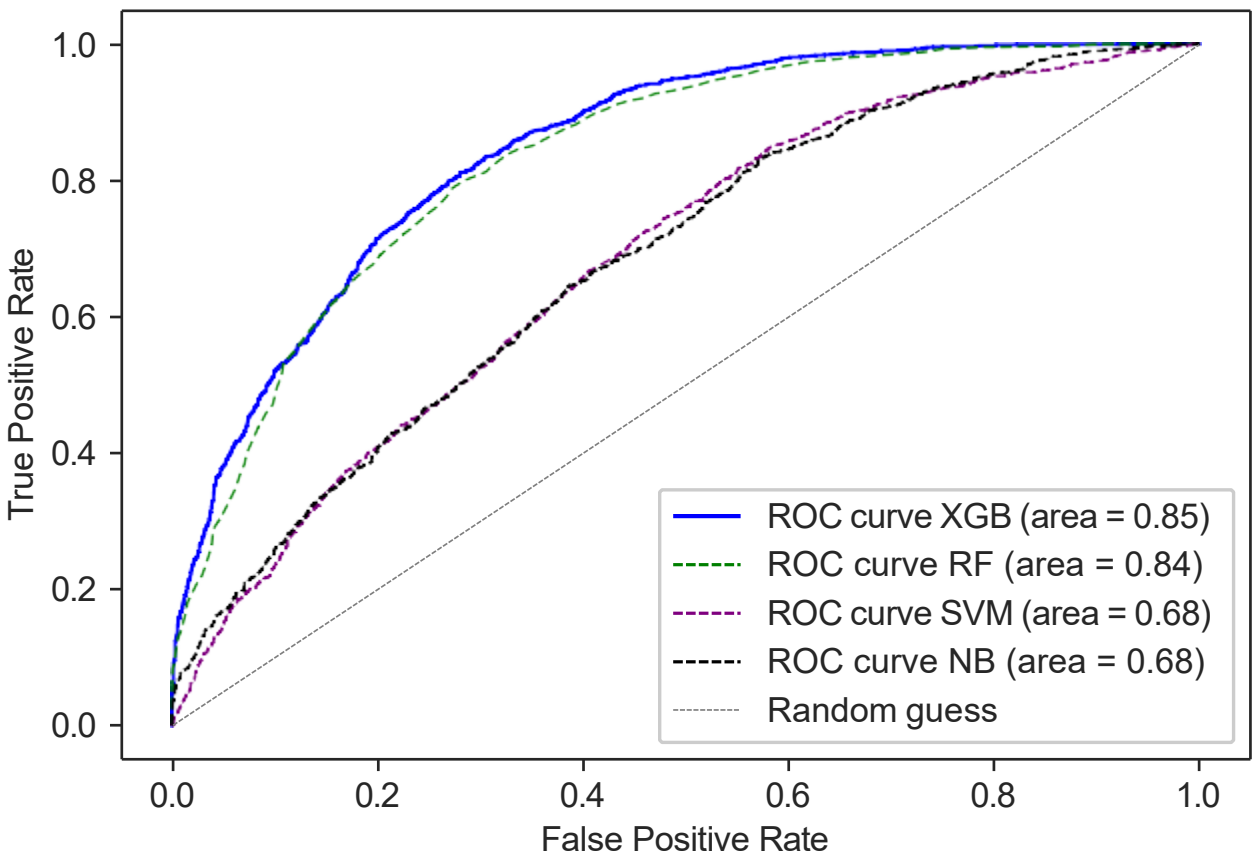

**FIGURE 11** The ROC curve results of metadata classification models in **RQ1**.

The performance of the metadata classification models is presented in Figure 11 as a Receiver Operating Characteristic (ROC) curve visualization. The ROC curve plots the True Positive Rate (TPR) against the False Positive Rate (FPR) at various classification thresholds for our binary classification task in **RQ1**. We employed ROC analysis to assess the classifiers’ performance in addition to the classical measures. The ROC visualization demonstrates that Random Forest and XGBoost algorithms (almost equally) outperform the other two classifiers in classifying issues based on metadata features. The precision, recall, and F-score performance measures for these classifiers are shown in Table 3.

*The Random Forest model trained on Bugzilla issue reports demonstrates superior performance in determining whether an issue report benefits from image attachments, excelling in precision and recall.*

### 5.1.2 | $\text{BERT}_{\text{Bugzilla}}$ model

We utilized the BERT-base-uncased model and fine-tuned it with a linear classifier trained on Bugzilla issue reports for the classification task of **RQ1**. The text of each issue report underwent preprocessing, including tokenization and cleaning as described in Sec 3.1, to prepare it for training.

Tuning results: We conducted experiments with various hyperparameters to achieve optimal performance of the BERT model [19] with babysitting [29] and grid search method [30]. Specifically, we experimented with two, three, and four epochs. We tested 16 and 32 for batch size, observing that larger batch sizes resulted in faster training times, while smaller sizes allowed for better generalization by capturing more nuanced patterns. We also evaluated maximum sequence lengths of 128, 256, and 512. Our experiments revealed that a learning rate of $5.00E - 05$ consistently performed well across all epochs and batch sizes. Notably, a batch size of 64 generally outperformed the smaller sizes, while the optimal number of epochs was dependent on the combination of learning rate and batch size. The results of these tuning processes are summarized in Table 4. Based on this analysis, we selected the following hyperparameter combination for training and evaluating our models: batch size of 64, learning rate of 5e-05, and four epochs. Figure 12 presents the average loss and F1-score of *BugzillaBERT* with four epochs and a batch size of 64.

| Epoch | Batch Size | Avg loss | F1 |
| --- | --- | --- | --- |
| 2 | 64 | 0.391 | 0.774 |
| 3 | 64 | 0.248 | 0.761 |
| 4 | 16 | 0.632 | 0.635 |
| 2 | 16 | 0.639 | 0.619 |

(a) Learning Rate: 1e-4

| Epoch | Batch Size | Avg loss | F1 |
| --- | --- | --- | --- |
| 2 | 64 | 0.437 | 0.765 |
| 3 | 64 | 0.380 | 0.767 |
| 4 | 16 | 0.232 | 0.759 |
| 2 | 16 | 0.411 | 0.767 |

(b) Learning Rate: 2e-5

| Epoch | Batch Size | Avg loss | F1 |
| --- | --- | --- | --- |
| 2 | 64 | 0.420 | 0.776 |
| 3 | 64 | 0.342 | 0.771 |
| 4 | 16 | 0.188 | 0.760 |
| 2 | 64 | 0.402 | 0.774 |

(c) Learning Rate: 3e-5

| Epoch | Batch Size | Avg loss | F1 |
| --- | --- | --- | --- |
| 2 | 64 | 0.400 | 0.780 |
| 3 | 64 | 0.303 | 0.767 |
| 4 | 16 | 0.175 | 0.758 |
| 2 | 16 | 0.394 | 0.778 |
| 3 | 32 | 0.258 | 0.772 |
| 4 | 64 | 0.156 | 0.760 |

(d) Learning Rate: 5e-5

| Epoch | Batch Size | Avg loss | F1 |
| --- | --- | --- | --- |
| 2 | 64 | 0.575 | 0.718 |
| 3 | 64 | 0.553 | 0.719 |
| 4 | 16 | 0.504 | 0.746 |
| 2 | 16 | 0.411 | 0.767 |

(e) Learning Rate: 1e-6

**TABLE 4** BERT Hyperparameter tuning results with a combination of learning rate (LR), epoch, and batch size tuning for textual classification model in **RQ1**.

Prediction results using *BugzillaBERT*: Figure 14 illustrates the training progress of our BERT language model by displaying its loss function curve during the training process. The chart demonstrates the validity of our BERT model

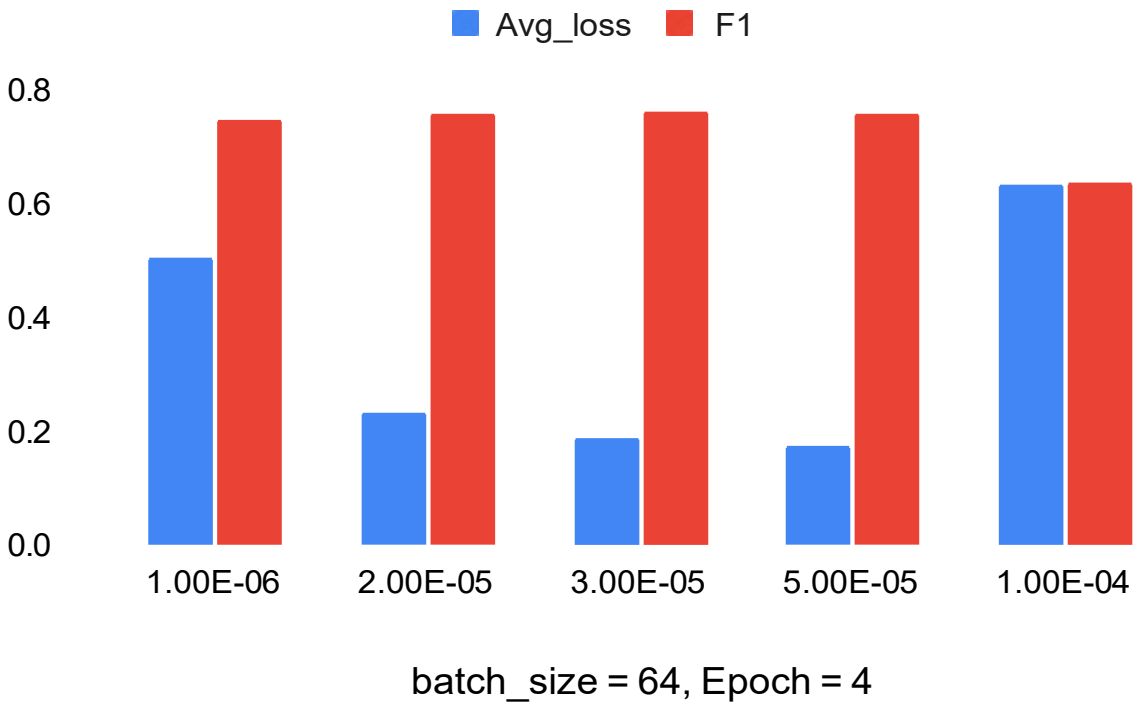

**FIGURE 12** Feature importance using permutation with different learning rates on BERT in **RQ1**.

and its training, including the convergence of the model, without overfitting or underfitting.

This evaluation results of *BugzillaBERT* are consistent with the findings in Figure 14. The *BugzillaBERT* model achieved an average F1-score of 0.76, and achieved an average F1-score of 0.77 when the training data. We found that the classifier achieves an average precision of 0.77 in terms of precision across all epochs and folds. Moreover, the *BugzillaBERT* model demonstrated a respectable average recall of approximately 0.74. Regarding the F-score, the model achieved an average accuracy of roughly 0.77, reflecting the overall correctness of the model’s predictions and consistently making accurate classifications across the different folds and epochs.

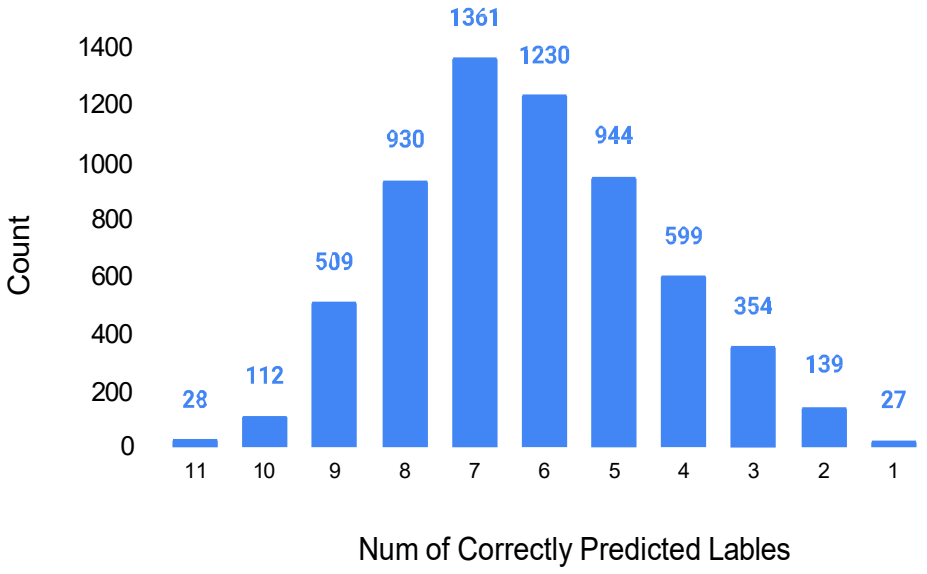

**FIGURE 13** The distribution of the correctly predicted labels per image in **RQ2**

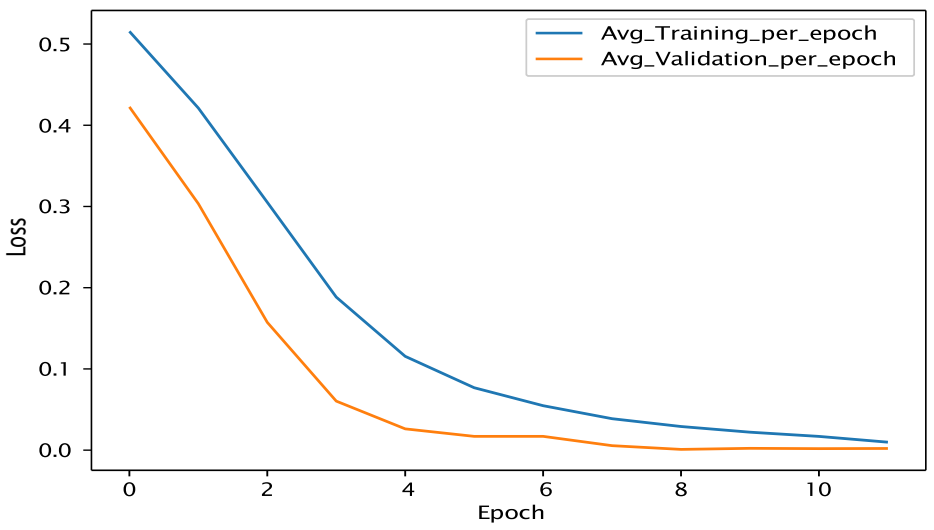

**FIGURE 14** The average loss curve of *BugzillaBERT* against training epoch in **RQ2**

*The BugzillaBERT model achieves a fair F1-score of 0.77 when predicting whether an image should accompany an issue report or not using the issue summary.*

### 5.1.3 | Ensemble learning models

To integrate the results of our metadata-based classifier with *BugzillaBERT*, we developed ensemble learning methods utilizing different voting strategies. We experimented with three approaches: random selection (flipping a coin to decide), negative voting (opting for ’No’ when in doubt), and weighted voting (relying on the more confident classifier).

The rationale behind these strategies is discussed in Section 4.1.3. Table 5 presents the results of combining the best-performing model from **RQ1** (Random Forest) with our *BugzillaBERT* for each voting strategy. Among the three strategies tested, the weighted voting method, which applies Equation 2 to assign confidence scores to each classifier's output, achieved the highest accuracy of 0.76.

Equation 2 is the equation to calculate the confidence level, which is the probability [5] difference between positive and negative predictions. This compares favorably to 0.74 for random voting and 0.73 for negative voting. The weighted voting method's superior performance can be attributed to its ability to leverage the strengths of each classifier by assigning more weight to the predictions of the more confident model. Equation 2 calculates the confidence level of each classifier, which was crucial in optimizing this approach.

We evaluated each strategy using precision, recall, and F1-score, finding that weighted voting consistently outperformed the others across all metrics. The findings suggest that the weighted voting method effectively harnesses the complementary strengths of the Random Forest and *BugzillaBERT* models, resulting in improved predictive performance. Future work could explore refining confidence calculations or incorporating additional models to enhance ensemble accuracy further.

**TABLE 5** The performance of ensemble learning of *BugzillaBERT* and Random Forest Classification model using three voting strategies in response to **RQ1**.

| Ensemble voting strategy | Precision | Recall | F1-score |
| --- | --- | --- | --- |
| Random selection | 0.50 | 0.50 | 0.50 |
| Negative voting | *0.69* | 0.76 | 0.76 |
| Weighted voting | 0.66 | *0.78* | 0.74 |

*The ensemble learning model, combining the negative voting strategy with BugzillaBERT, shows promising results in predicting whether image attachments can facilitate communication in a given issue report. The model achieves an F1-score of 78.7%, indicating its effectiveness in assisting developers in improving communications within bug reports.*

## 5.2 | What Type of Images Should a Developer Add? (RQ2)

For **RQ2**, we addressed a multilabel classification problem based on the issue's text summary to derive our conclusions. We utilized binary relevance from scikit-learn for problem transformation, enabling us to train multiple classifiers independently and optimize performance for each label. This approach allowed us to handle imbalanced classes for each label separately, addressing challenges such as skewed distributions.

The dataset is comprised of labeling data of 6,234 images by 492 distinct workers collected from *Mturk*, as mentioned in 3.2.

As discussed in Section 3.1, our preprocessing process includes converting all words to lowercase, removing stop words using the default list from NLTK, eliminating punctuation, noise, insignificant symbols, and emojis, and then text lemmatization to map words to their root forms.

We needed to make ten predictions for each issue, each corresponding to one of ten image types. Each image has ten labels to predict, and the number of correctly predicted labels for each image can range from zero to ten. We employed classification models, e.g., Random Forest, SVC as introduced in Section 4.1.1, with hyperparameters tuned using the baby-sitting method and the grid search method. Evaluation metrics included precision, recall, and F1-score to provide a comprehensive performance assessment.

[5] https://scikit-learn.org/stable/modules/generated/sklearn.ensemble.RandomForestClassifier.html

Figure 15 shows the percentage of correct and wrong predictions for each label as the result of our cross-validation. We observed that the classifier performed better in identifying the image types of *Algorithms/Concepts*, which generally have distinct characteristics from the others in the text of the questions, followed by distinguishing *CPU/GPU performance* images, which also have distinct and often particular Windows views. However, our model struggled to differentiate between menus and dialog boxes using the text issue summaries provided in the issue reports.

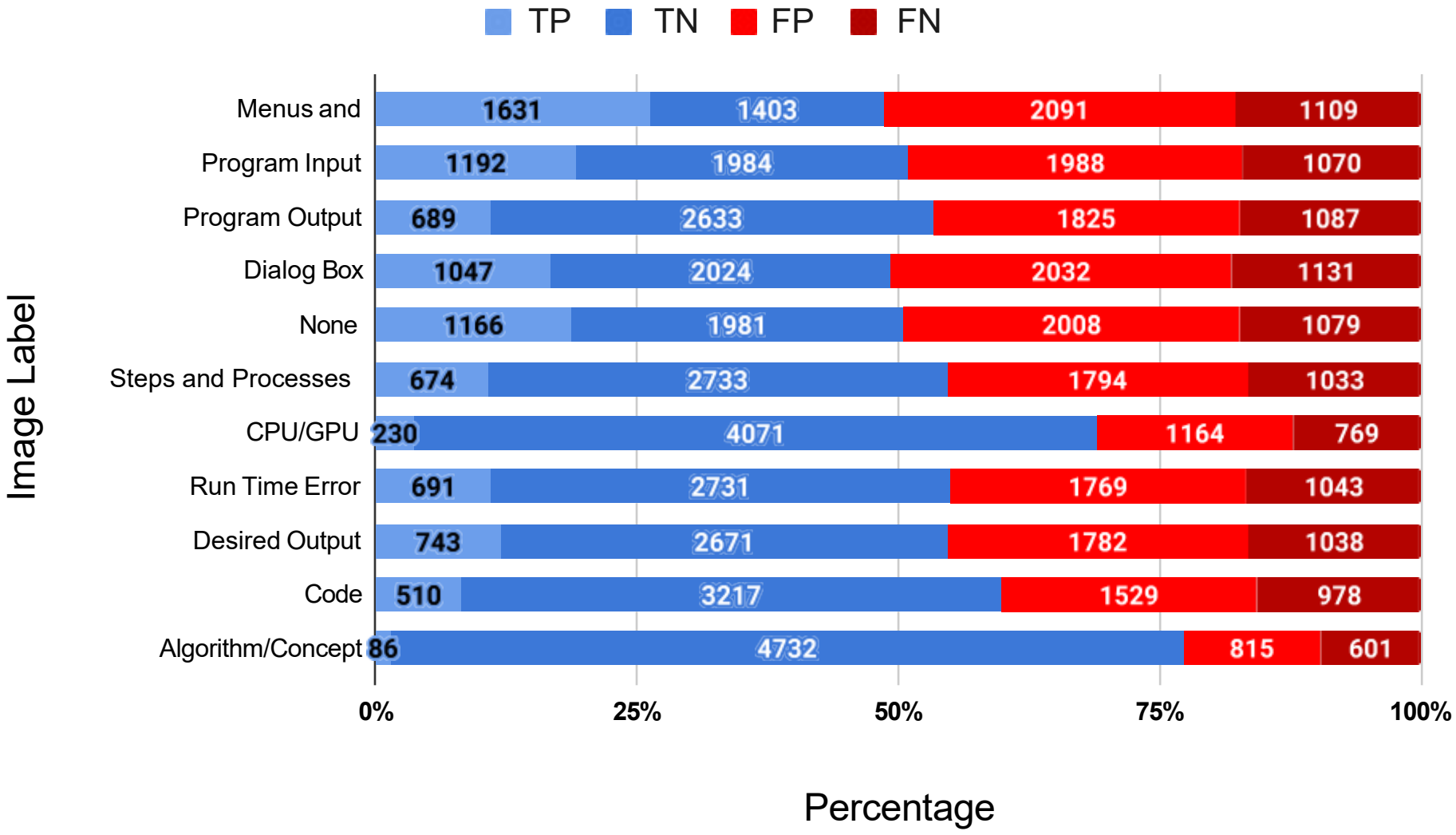

**FIGURE 15** The prediction distribution of image types for **RQ2**

Figure 13 displays the distribution of correctly predicted labels per image in our model. Our model correctly predicts five or more labels for 82.1% of cases and more than five labels for 66.9% of the images. On average, the model correctly predicts 6.23 labels per image, indicating its high accuracy in recognizing multiple attributes in an image.

Figure 15 shows the percentage of True Positive (*TP*), True Negative (*TN*), False Positive (*FP*), and False Negative (*FN*) predictions among all predictions for the ten labels used in **RQ2**. *TP* represents correctly identified labels, *TN* indicates correctly rejected labels, *FP* refers to incorrect identifications, and *FN* refers to missed labels. From the diagram, we observe that for nine out of the 10 possible labels, our model correctly predicts labels (both *TP* and *TN*) more than 60% of the time. Among these image labels, the model’s performance on *Algorithm/Concept Description* and *CPU/GPU Performance* is notably better, achieving an average accuracy of 68.99% and 77.29% respectively. These results demonstrate the model’s effectiveness in accurately identifying key attributes, particularly those with distinct characteristics.

The significance of these findings lies in the model’s ability to aid in automated image classification, potentially improving efficiency in tasks such as bug tracking and report generation. As the first study in this direction, our results form a baseline model.

*A Gaussian Naive Bayes classifier trained on the text of issue summaries can predict the type of image to complement an issue report, achieving correct predictions for the majority of labels (i.e., more than five labels) in 66.9% of the cases. This performance highlights the classifier’s capability to effectively identify relevant image types based on textual descriptions, suggesting its potential utility in automating the process of enhancing issue reports with appropriate visual content.*

## 5.3 | What is the developers’ perception of the value of image recommendations for issue reports? (RQ3)

We conducted a qualitative analysis with 12 developers to evaluate the effectiveness of our recommendations for 90 issue reports (Section 4.3). The developers were asked to review the recommended image type for each issue and provide feedback on whether the recommendation was appropriate. Each participant reviewed the recommendations for 15 issue reports. In this way, each issue report and its associated recommendations derived from the predictions in **RQ1** and **RQ2** were evaluated by two independent developers.

Among the 12 participants, six had one to three years of experience in software development, while the others had more than three. Nine of them stated that they very frequently ($= 5$) communicate through sharing images in their day-to-day life. This is while ten participants stated that they sometimes or more often ($>= 3$) post images related to their development tasks. Figure 16 - (a) and Figure 16 - (b) summarize the demographic information of our survey participants.

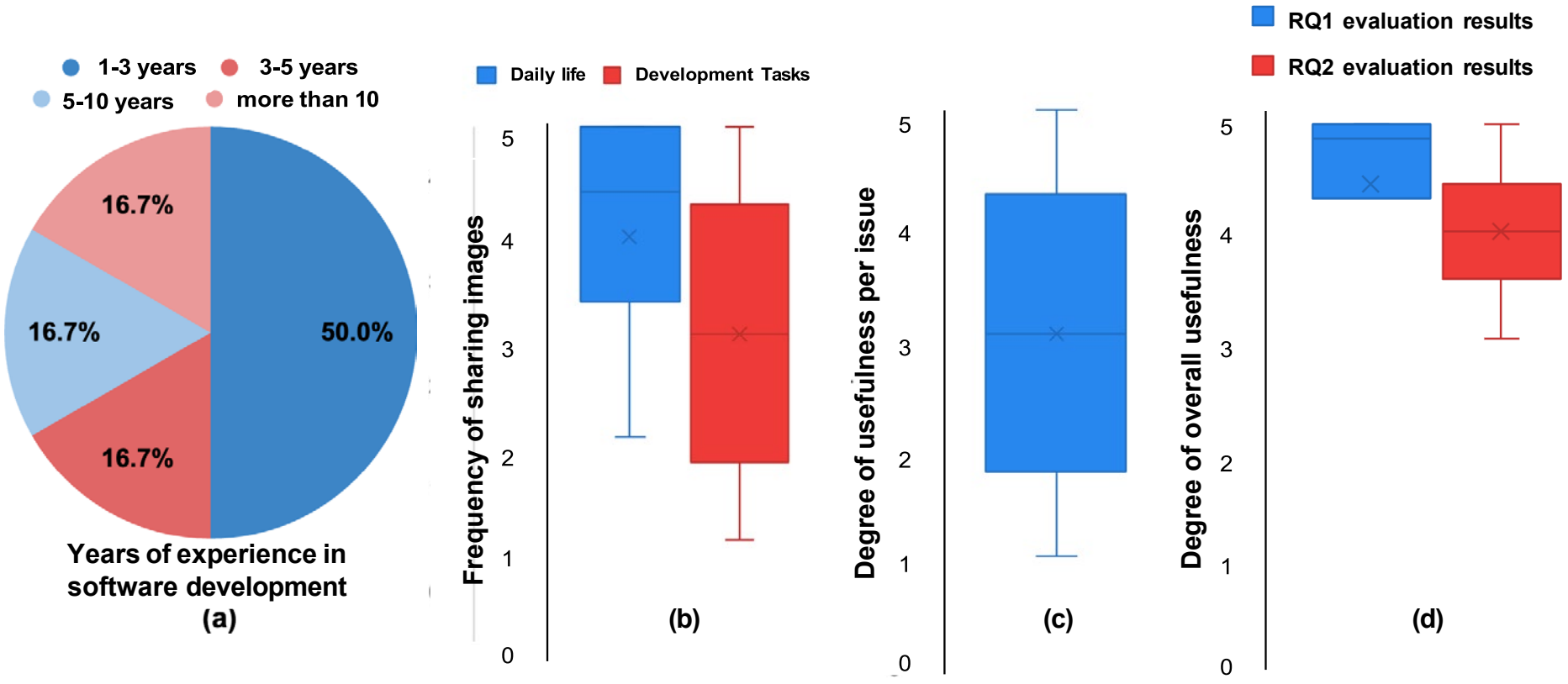

**FIGURE 16** **(a)** Years of experience in software development and the frequency of sharing images in daily life and **(b)** software development tasks from our survey participants. Perceived usefulness of **(c)** the need for and the type of image predictions for each of the 90 issues, and **(d)** the overall perceived usefulness of the 15 recommendations provided to the developer.

We presented issue reports along with our recommendations regarding whether an image should be attached and, if so, what type (both **RQ1** and **RQ2**). Participants rated each recommendation using a five-point Likert scale. After evaluating all 15 issue reports assigned to them, participants completed a survey about the value of images and the image recommendations they received across the reports. These results are shown in Figure 16 - (c) and Figure 16 - (d).

Our survey participants found the recommendations generated by our method to be highly useful (31.2%) or very useful (27.7%) in 58.8% of the cases. In these cases, both developers evaluating the same issue report considered the recommendations useful. Additionally, 34.5% of the developers found at least one of the recommendations to be highly useful. Conversely, only 6.7% of the recommendations were perceived as less useful by the developers.

Even among the 6.7% perceived as less useful, both developers reached a consensus on the lack of usefulness in only 3.4% of the cases. Furthermore, when asked about the overall perceived value of the recommendations in practice, 75% of the participants rated them as useful or highly useful. Only three participants considered the overall recommendations to be relatively useful (rating them as three on our Likert scale). We could not identify any specific factors related to their experience, such as their level of experience or tendencies in sharing images, that influenced their ratings.

*75% of the developers found our method’s overall design and recommendations practically useful. Additionally, 93.3% of the recommendations were deemed highly useful by at least one developer.*

The developers’ feedback also provided valuable insights into areas where the model could be improved, such as the need to consider additional factors beyond the issue summary when making recommendations.

*“I think the model better consider more project-specific context and the team’s usual practice, and developer personal preferences to make the recommendations more spot-on.”*

Furthermore, the qualitative analysis indicates that the recommendations are generally useful to the developers, as the majority of them found the recommendations helpful and relevant to their work. Some envision further usage of these results:

*“These [recommendations] could be useful for our team not only in our task management (Jira) but also in our Slack . . . I can imagine this would reduce our back-and-force questions.”*

# 6 | DISCUSSION

We performed comprehensive experiments to discuss different possibilities and design choices for **RQ1** and **RQ2**. This work builds on a broad body of prior research spanning requirements engineering, software analytics, release planning, software evolution, developer collaboration, and AI-assisted software engineering. We situate our contribution within this wider research context, drawing on its methodological perspectives, empirical investigations, and supporting research artifacts [31, 32, 33, 34, 35, 36, 37, 38, 39, 40, 41, 42, 43, 44, 45, 46, 47, 48, 49, 50, 51, 52, 53, 54, 55, 56, 57, 58, 59, 60, 61, 62, 63, 64, 65, 66, 67, 68, 69, 70, 71, 72, 73, 74, 75, 76, 77, 78],[79, 80, 81, 82, 83, 84, 85, 86, 87, 88, 89] and [90, 91, 92, 93, 94, 95, 96, 97, 98, 99, 100, 101].

## 6.1 | The Impact of Issue Status on RQ1 Predictions

We observed that the majority of the images were posted on *Bugzilla* within the discussion thread rather than in the initial issue report. Additionally, based on a literature survey involving discussions on *Stack Overflow* and *Bugzilla*, we found that in 87.8% of the surveyed posts, the inclusion of an additional image provided valuable information. Building on these observations, we formulated a hypothesis that if a developer chose to attach an image during a conversation, it was likely a correct decision, as it often added value. However, it’s important to note that not all issues on Bugzilla, whether with or without images, are necessarily resolved.

**TABLE 6** The F1-score of metadata and textual classification models on *Unsolved*, *Solved*, and *All* datasets

| Data | Classifier | Unsolved | Solved | All |
| --- | --- | --- | --- | --- |
| Metadata | SVC | 0.57 | 0.62 | 0.61 |
| Metadata | Random Forest | 0.71 | *0.76* | 0.74 |
| Metadata | Naive Bayes | 0.61 | 0.53 | 0.58 |
| Metadata | XGB | 0.71 | 0.75 | 0.74 |
| BugzillaBERT | BERT | 0.73 | *0.77* | 0.76 |

Moreover, the status of an issue might affect the validity of the recommendations we provided in **RQ1**. We hypothesized that if an issue with an attached image remains unsolved, it suggests that adding images is of limited usefulness. We divided the dataset into subsets based on issue status to test this hypothesis and reran the evaluations. This allowed us to assess how the issues’ status impacts the classification models’ performance. *Unsolved* dataset contained issue reports in one of the statuses *New*, *Unconfirmed*, *Reopened*, or *Assigned* as defined on *Bugzilla*[6]. We also created the *Resolved* dataset containing the reports with the status *Resolved*, *Verified*, or *Closed*.

The results presented in Table 6 show a clear trend in the performance of the classification models across the different datasets. Specifically, we observed a consistent but trivial increase in the mean F1-score for the three machine learning classification models (RF, SVM, XGB) trained on the *unsolved*, *resolved*, and *all* datasets. However, the difference is minimal when comparing prediction performance across these subsets ($\sim 2\%$). Therefore, we consider the impact of issue report status to be negligible in this scenario.

## 6.2 | Using Simple Text Classification Techniques Instead of BERT (RQ1)

Before developing *BugzillaBERT*, we experimented with four traditional, non-transformer-based text classification techniques: Random Forest, XGB, Gaussian Naive Bayes, and SVM. We used TF-IDF for text representation and evaluated the performance of these models. Table 7 presents the results for issues with different statuses: *Resolved*, *Unresolved*, and *All*.

While we anticipated better results with *BugzillaBERT* through extensive training and tuning, it only achieved a slightly improved F-score of 0.77. In comparison, a simpler Stochastic Gradient Descent (SGD) [7] model achieved an F-score of 0.73. Thus, in scenarios where computational resources are limited, or explainability is required, the SGD model might also be a viable choice for **RQ1**. Overall, while *BugzillaBERT* offers superior performance in terms of F-score, the advantages of using SGD make it a valuable choice when considering the trade-offs between complexity, resource availability, and the need for model interpretability.

## 6.3 | Voting Strategies (RQ1)

We conducted experiments with three different voting strategies to implement our ensemble learning model in **RQ1**. The best performance result after comparing the three voting strategies with ensembling *BugzillaBERT* and Random Forest is shown in Table 5. The other results of the three voting strategies with other metadata classification models

[6] https://wiki.documentfoundation.org/QA/Bugzilla/Fields/Status

[7] https://scikit-learn.org/stable/modules/sgd.html

and text classification models are also listed in Table 8.

According to this comparison result, we identified the negative voting strategy as the best for creating an ensemble method of metadata-based Random Forest classifier and *BugzillaBERT*. The weighted voting method only performed slightly better than the standalone classifiers.

## 6.4 | Using Issue Reports’ Metadata for Predicting Image Type (RQ2)

In response to **RQ2**, we presented the results of utilizing the issue’s text summary for predicting image types (see Section 5.2). To tackle this multi-label classification challenge, we applied a binary relevance transformation. We trained a Random Forest model to assess the feasibility of predicting issue types based on metadata. Similar to our approach in **RQ1**, we also conducted experiments using the issue’s metadata for this task. We employed feature selection and explored various subsets of metadata attributes to address **RQ2**. However, neither the feature selection process nor the model performance comparison showed significant or insignificant features. Consequently, we used all features for the training of classification models, consistent with the features used in **RQ1**.

We achieved an F1-score of 52.4%, which was relatively low. Consequently, we shifted our focus to prediction based on issue summaries, as discussed in Section 5.2.

# 7 | THREATS TO VALIDITY AND LIMITATIONS

## 7.1 | Construct Validity

Threats to construct validity relate to the potential bias of our survey in **RQ3**. The survey was conducted with 12 participants with various software development experience; all have used Bugzilla before. However, the results could still be biased and cannot be generalized to other audiences. Further evaluations of more participants with various backgrounds are needed to consolidate the evaluation.

In **RQ1**, while we carefully selected relevant features by feature selection approaches and tested multiple techniques, it is possible that other features could have improved the model’s performance. Similarly, the hyperparameters tuning process could introduce bias to the model training. Although a systematic approach was leveraged to find the relatively optimal hyperparameters, it is possible that other hyperparameters could have resulted in better performance.

**TABLE 7** The F1-score of simple text classifiers for **RQ1**

| Model | Unsolved | Solved | All |
| --- | --- | --- | --- |
| TF-IDF + SGD | 0.71 | 0.73 | 0.75 |
| TF-IDF + RF | 0.70 | 0.71 | 0.73 |
| TF-IDF + MultinomialNB | 0.69 | 0.71 | 0.73 |
| *BERT* | 0.74 | *0.77* | *0.76* |

**TABLE 8** The F1-score performance ensemble learning models of text and metadata. These results should be compared with the performance of metadata classification models in Table 6, and text classification models in 7.

| **F1-score** | Metadata Clfs | **metadata:RF,** | **metadata:XGB,** | **metadata:GNB,** | **metadata:SVM,** |
| --- | --- | --- | --- | --- | --- |
| Ensembling Methods | Text Clfs | **text:TF-IDF&RF** | **text: TFIDF&RF** | **text:TFIDF&RF** | **text:TFIDF&RF** |
| RandomSelection Ensemble | - | 0.70 | 0.72 | 0.56 | 0.59 |
| Negative Voting Ensemble | - | 0.71 | 0.69 | 0.74 | 0.69 |
| Weighted Ensemble | - | 0.75 | 0.75 | 0.61 | 0.73 |

## 7.2 | Internal Validity

Threats to internal validity relate to the selection of evaluation metrics, which can also affect the model’s performance. Although we used F1-score and ROC curve analysis in our study, other metrics, such as precision and recall, may lead to different conclusions.

## 7.3 | External Validity

Threats to external validity relate to the training data, which are historical issue reports. The quality of the dataset can impact the performance of the machine learning models. As our dataset consisted of twelve main products’ issue reports extracted from Bugzilla, it might not be fully representative of all issue-tracking systems or software development projects. The data may be biased toward certain types of issues or projects, limiting our findings’ generalizability. We mitigated this risk using balancing methods.

Finally, the status of the chosen issue reports used in the training dataset poses some threats to validity. We categorized issues according to their Bugzilla status into either *resolved* or *unresolved* datasets. In **RQ1**, for both machine learning and deep learning classification models, those who trained with *resolved* generally achieve higher performance compared with those trained with *unresolved*. At the same time, the performance of the models trained with *total* training data, stands in the middle place between the two groups. However, we consider this a relatively trivial risk as the difference between the performance of the best classifier on each dataset was only 0.3 in the F1-Score (See Table 7). While selection bias and data quality can limit generalizability, the identification of relevant features and optimal hyperparameters guided future practical applications in our study on Bugzilla.

# 8 | RELATED WORK

Research by Bettenburg et al. [1] underscores the importance of high-quality bug reports. They found that reports lacking clear reproduction steps, expected behavior, and relevant logs significantly hinder debugging. Methods for automatically improving the quality of issue reports are a long-standing problem, especially for developers who are not experts in issue reporting. The main problem with issue reporting is the lack of experience in issue reporting that most developers have when they report issues they have. There are many studies about how to enhance the quality of issue reports, one of them being the use of templates that guide users in providing detailed and structured information. For instance, software platforms like JIRA and GitHub offer issue templates that prompt users to include critical details, including *Expected Result*, *Logs*, and *Reproduction Steps* [102, 103].

Several techniques and tools have been developed to automatically capture the relevant information. One notable example is the tool *Cuezilla* introduced by Zimmermann et al. [104], which measures the quality of issue reports and automatically captures and attaches relevant context information to bug reports. In their paper, they also find the most severe problems with issue reports are errors in *steps to reproduce* (S2Rs) and incomplete information, which leads the developers astray during bug resolution [104]. Further studies showed that including screenshots has a notable impact on improving bug reports [104].

## 8.1 | Natural language processing on issue report

Moreover, natural language processing (NLP) techniques are also commonly used to help with bug fixing [105, 106, 107]. Tarar et al. [108] introduce the automatic generation of bug report summaries, which can save time and increase efficiency during the development process. Lamkanfi et al. [109] proposed a model to predict the severity of bug reports based on other information about the bug report, particularly on the textual description. Their approach achieves a reasonable performance on the reported bug data from three open-source communities (Mozilla, Eclipse, and GNOME).

## 8.2 | Visual application in Software Engineering

The use of visual aids in software engineering has a long and extensive history, spanning from visualizing the software development life cycle to representing algorithms for debugging [110, 111]. One of the recent uses of image analysis in software engineering focuses on software testing to detect duplicate test reports in crowd-testing platforms, leading to an increasing number of related publications [112, 113]. There are also a series of other studies, for example, tracking the eye movement of software developers [114].

The earlier version of this study by Nayebi et al. [7] was the first to investigate the impact of image sharing on these platforms. In their study, they show that there is an increasing trend of sharing images on two popular platforms, *StackOverflow* and *Bugzilla*, and they forecast a possible future when images will become a dominating means of communication in developers’ social coding environments. Moreover, visual attachments play a critical role in conveying an issue’s context and other specifics. The study by Bissyandé et al. [115] demonstrated that bug reports accompanied by screenshots are more likely to be resolved quickly. Their research showed that visual information helps bridge the communication gap between non-expert reporters and developers, making it easier to understand and replicate the reported issues.

## 8.3 | Analysis of Bugzilla Issue Reports

In our study, we use Bugzilla as our main data resource. Bugzilla is an active and popular repository and community for software engineering research and software repository mining.

In recent times, the academic world has displayed a strong fascination with different facets of social coding platforms [116, 117, 118, 119], examples include contemporary version control systems like GIT and the methods and tools aimed at enhancing the productivity of software developers [120, 2, 121]. Bugzilla is an open-source platform where software maintenance requests can be grouped, implemented, and addressed by project maintainers and developers with different skills and commitment levels [122, 123].

However, Anvik et al. talk about the drawbacks of manual triaging are not able to address the increasing number of issues. In 2005, a certified maintainer from the Mozilla Software Foundation made the following comment on this situation: “Everyday, almost 300 bugs appear that need triaging. This is far too much for only the Mozilla programmers to handle” [124].

The reports that are posted on issue-tracking systems such as Bugzilla or JIRA, are called bug/issue reports. How to analyze and utilize these issue report data has gained focus in recent years. Barraza et al. [125] proposed Software Reliability models and analyzed Bugzilla issue reports using models for software engineering studies. With the evolution of development tools, communication channels have increased to facilitate seamless collaboration and communication among developers [126].

## 8.4 | Duplicate issue report detection application

Duplicate reports have been one of the biggest problems in the maintenance of issue-tracking systems, and the maintenance phase accounts for almost two-thirds of the total effort in normal software development processes [127]. To detect and remove the duplicate reports, Wang et al. [128] proposed SETU, a duplicate crowd-testing report detection tool that combines textual descriptions and reports screenshots. Their evaluation results showed that SETU significantly outperformed other similar approaches. Cooper et al. [129] introduced a similar tool, TANGO, that integrates visual and textual information for visual bug reports, reducing 60% of developer effort under its optimal configuration. Stocco and colleagues suggested a method called VISTA for visual test repair [130]. VISTA demonstrated the ability to resolve 81% of such issues. The study also revealed that, on average, 2.8% of layout-based and 3.9% of visual test methods exhibit fragility and require maintenance [130]. Choudhary et al. introduced WebDiff for identifying cross-browser issues by visually comparing the appearance of rendered web pages [131]. This innovation paved the way for subsequent research in learning image features [132] and image-based web testing [133, 134].

In summary, the integration of automated tools that capture comprehensive context, combined with advanced NLP techniques and visual aids can substantially improve the quality of issue reports. Our work contributes to this growing body of research by providing appropriate recommendations of screenshots to guide reporters toward high-quality, visually enriched bug reports.

# 9 | FUTURE WORK

Future work could enhance our method’s accuracy by leveraging the full descriptions of issue reports, providing a richer context for predictions. Furthermore, while ImageR is currently designed as a recommendation tool to assist developers in including images while drafting issue reports, a potential extension could introduce a verification feature. This enhancement would enable the tool to assess the relevance and appropriateness of images attached to issue reports by developers after submission, further improving its functionality and impact.

Conducting various qualitative evaluations on the visual content of social platforms is worth investigating. To improve its generalizability, ImageR can further be adapted to work on more platforms and publicly available datasets: *GitHub Issues*, *StackOverflow questions*, and the *JIRA open-source dataset*.

Moreover, considering extending the work by including cross-window screenshot capture by addressing browser permission constraints to enable automatic recording of user screenshots across multiple application windows, and further improve user experience. Considering that this work is the first study in the field to recommend images for improving developers’ communication, we believe this research will pave the way for further discussions on visual tools to enhance developers’ productivity and promote inclusivity within our software teams.

# 10 | CONCLUSION

The popularity of image sharing in social networks has also impacted social coding platforms, leading to the need for tools that can assist developers in enhancing issue reports. We aimed to find out when developers should add images to issue reports (RQ1). We used supervised learning with Bugzilla dataset information and sequence-to-sequence models to do this. Then, we investigated the specific types of images developers should use in their issue reports (RQ2). For this, we employed supervised learning, and for each issue, the report predicted whether an image type should be amended or not. We then gathered feedback from developers to understand how they perceive the value of image recommendations in practice (RQ3). We did this by having 12 developers evaluate 90 issue reports. The quantitative and qualitative evaluations demonstrate the usefulness of our method in recommending images. The Random Forest model outperforms other models in determining whether images should accompany an issue report (F1-score = 0.74), while the *BugzillaBERT* model achieves a fair F1-score of $0.77$ in predicting the necessity of image inclusion. Furthermore, the Gaussian Naive Bayes classifier can predict the type of image to accompany an issue correctly for 66.9% of the cases. Lastly, developers have found the predictions generated by our proposed method to be highly valuable, with 75% of them expressing practical utility in the overall design and recommendations of our approach. Additionally, a significant 93.3% of the recommendations were considered (highly) useful evaluations by at least one developer.

# Replication

The full replication package of this study can be found in the repository. This package provides a sample of 6,234 data points which upon acceptance will be fully published and hosted publicly.

# 11 | AUTHOR CONTRIBUTION

Xuchen Tan: Writing – original draft (lead); Conceptualization (equal); writing – review and editing (equal); Maleknaz Nayebi: Supervision (lead); Conceptualization (equal); writing – review and editing (equal) Deenu Gengiti: Software (lead).